\documentclass[reprint, 
 amsmath,amssymb,
 aps, 
pra,
longbibliography]{revtex4-2}
\usepackage{subcaption}
\usepackage{graphicx}

\usepackage{bbold}
\usepackage{comment}
\usepackage{tikz}
\usetikzlibrary{calc}
\usepackage{color}
\usepackage{physics}
\usepackage{xcolor}
\usepackage{multirow}
\usepackage{amsfonts}
\usepackage[colorlinks]{hyperref}
\usepackage{amsmath, amsthm, mathtools}
\hypersetup{
  colorlinks=true,
  urlcolor=blue,
  linkcolor=blue,   
  citecolor=blue    
}
\newtheorem{theorem}{Theorem}

\newtheorem{definition}{Definition}

\usepackage{dsfont}

\newcommand\etal{\emph{et al.~}}

\begin{document}

\title{
Bigger Polygons, Better Holography: Qudit Error-Correcting Codes from Graph States
}

\author{Arjun D. Shettigar}
\email{arjunshettigar708@gmail.com}
\email{sad21ms026@iiserkol.ac.in}
\author{Sourin Das} 
\email{sourin@iiserkol.ac.in}

\affiliation{Department of Physical Sciences, Indian Institute of Science Education and Research Kolkata, Mohanpur, West Bengal 741246, India}

\date{\today}
\begin{abstract}

In the AdS/CFT correspondence, an operator at the centre of the bulk can be reconstructed from any connected region covering more than half of the boundary, wherever it lies. Perfect tensor-network models reproduce this only roughly. In the HaPPY code, the required fraction varies from $0.524$ to $0.724$ with the position of the region. Here we construct qudit holographic codes in which this fraction is less dependent on the position. The building blocks are absolutely maximally entangled (AME) graph states of $2m$ qudits of prime dimension $p$, chosen so that the codewords of the associated $[[2m-1,1]]_p$ code are invariant under cyclic permutations, matching the symmetry of the tiling. We derive the necessary and sufficient condition for this symmetry and prove that no such AME graph states exist for $2m=4,8,10,12$. We find solutions for $2m=6$ for every prime $p$, and for $2m=14$ and $18$ for $p=5,7,11$. The latter yield codes on the $\{13,4\}$ and $\{17,4\}$ hyperbolic tilings, where the fraction varies only from $0.469$ to $0.546$ and from $0.475$ to $0.534$, respectively. The worst case value is closer to $0.5$ as compared to the HaPPY code and the difference between the best and worst case, which signifies the positional dependence of the boundary region, is also smaller. No-cloning requires the best and worst-case fractions to sum to more than 1. Our codes reach $1.016$ and $1.008$, hence satisfying it. Unlike the HaPPY code, both have a nonzero erasure threshold, with lower bounds of $1/70$ and $1/117$ and a failure probability that falls doubly exponentially with the number of layers.

\end{abstract}
\maketitle

\section{Introduction}
\label{sec:introduction}

The holographic duality or AdS/CFT correspondence \cite{Maldacena_1999,Gubser_1998,witten1998antisitterspaceholography}, posits that there is an equivalence between a quantum gravitational theory on a (d+1)-dimensional asymptotically AdS space and its d-dimensional boundary which is described by a CFT. Properties similar to the AdS/CFT correspondence were observed in MERA-like tensor network \cite{Vidal-MERA-preq,MERA-Vidal} by Swingle \cite{Swingle_2012,swingle2012constructingholographicspacetimesusing}. The bulk quantum information is redundantly encoded in boundary degrees of freedom in a manner naturally described by quantum error correction \cite{PhysRevA.52.R2493,Calderbank_1996,PhysRevLett.77.793,PhysRevA.55.900} and this connection between AdS/CFT and quantum error correction was shown in \cite{Almheiri_2015}.\par
A tensor-network model of this perspective was described by Pastawski \etal~\cite{Pastawski_2015}, who constructed a holographic code from the $[[5,1,3]]_2$ code~\cite{laflamme1996perfectquantumerrorcorrection,Bennett_1996} within the framework of stabilizer quantum error correction \cite{Gottesman_1996s,gottesman1997stabilizercodesquantumerror,Calderbank_1997orth,calderbank1997quantumerrorcorrectioncodes,Nielsen:2012yss}. This construction known as the HaPPY code, which is a stabilizer code, uses perfect tensors to prepare a tensor network that reproduces key features of the AdS/CFT correspondence, i.e., the bulk operator pushing and reconstruction \cite{Hamilton_2006b,Morrison2014, Pastawski_2015} and the Ryu-Takayanagi formula \cite{Ryu_2006,Ryu_2006ext, Pastawski_2015}. Alternate  constructions have also been studied, for example, random tensor networks \cite{Hayden_2016, qi2018spacetimerandomtensornetworks}, hyperinvariant tensor networks \cite{evenbly2017, Steinberg_2022}, Majorana dimer and matchgate networks \cite{Majoranadimer,Jahn_2022}, etc. These developments establish holography as a quantum error-correcting code encoding of bulk information on the boundary. A detailed review can be found in \cite{harlow2018tasilecturesemergencebulk,dejonckheere2018modavelecturesbulkreconstruction,Jahn_2021}. This work is mainly focused on the perfect tensor-network model which reproduces key features of the AdS/CFT correspondence using holographic error correcting codes built using perfect tensors which are stabilizer states.\par
Quantum error correction and the stabilizer formalism in particular, is extended to the case of non-binary qudits \cite{rains1997nonbinaryquantumcodes,ashikhmin2000nonbinaryquantumstabilizercodes,Chau,1999,GRASSL_2004,grasslquditstab,twistedcodes,article}. A quantum error-correcting code, extended to qudits, is denoted $[[n,k,d]]_p$, where $n$ is the number of physical qudits, $k$ is the number of logical qudits, $d$ is the code distance, and $p$ is the dimension of the logical qudit. When the distance is not explicitly required, we use the notation $[[n,k]]_p$. While the HaPPY code construction is qubit-based, it is possible to prepare qudit-based perfect tensor models of holography. An example of a 3-qutrit code is described in \cite{Almheiri_2015,Pastawski_2015}. \par
In this work, we seek to construct qudit based perfect tensor network models of holography. Particularly, we seek to identify which quantum states can be used to construct the perfect tensor model of holography within the class of prime-dimensional graph states, construct holographic codes using these graph states, and study their operator reconstruction properties. Graph states are states which can be represented with a graph ~\cite{Briegel_2001,Rauss,Hein_2004,hein2006entanglementgraphstatesapplications,Van_den_Nest_2004,sudevan2022nqubitstatesmaximumentanglement,Markham_2008}\cite{bahramgiri2007graphstatesactionlocal,Gaeta_2015,Keet_2010,Chen2016}. Graph states are particularly well suited to this problem as their adjacency matrices encode entanglement structure\cite{helwig2013absolutelymaximallyentangledqudit} and they can be used to define stabilizer codes \cite{Schlingemann_2001,schlingemann2001stabilizercodesrealizedgraph,Grasslll,yu2007graphicalquantumerrorcorrectingcodes,Cross_2009,Looi_2008,Hu_2008}. As we will see, restricting the search to graph states helps in formulating an exact search algorithm to identify the suitable states to build the holographic code. Furthermore, we require the perfect tensor to have a certain symmetry in its legs, and using graph states helps visualize this symmetry clearly in its graph. Recent work is being carried out towards experimental realization of holographic codes built from graph states \cite{AnglesMunn,steiner2026holographicquantumcodestrapped}. Finding different graph state based holographic codes will also contribute in this direction in the future. Furthermore, contracting graph states gives a stabilizer state \cite{AnglesMunn}, which implies that the holographic code built using graph states is a stabilizer code, encoding the bulk qudits into the boundary qudits. Stabilizer circuits can be efficiently simulated on a classical computer \cite{gottesman1998heisenbergrepresentationquantumcomputers, de_Beaudrap_2013}, and thus many of the holographic codes error correcting properties  can be studied. 
\par
\begin{figure}[hbt]
\centering
\includegraphics[width=0.5\linewidth]{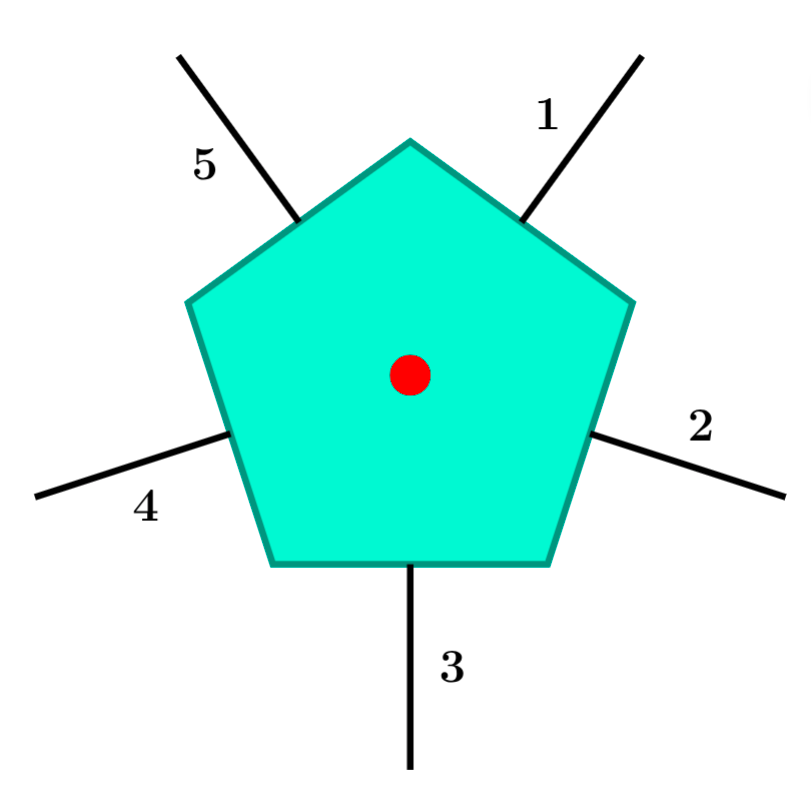}
\caption{The tensor representation of the $[[5,1,3]]$ code. The bulk leg or the red dot is the logical input qudit. The pentagon represents the encoding isometry and the 5 side legs represent the 5 physical qudits that the logical qudit is encoded into. This code is invariant under cyclic permutations of the physical qudits and the corresponding 6 qubit state is AME}
\label{fig:pentagon}
\end{figure}
\begin{figure}[hbt]
\centering
\includegraphics[width=0.7\linewidth]{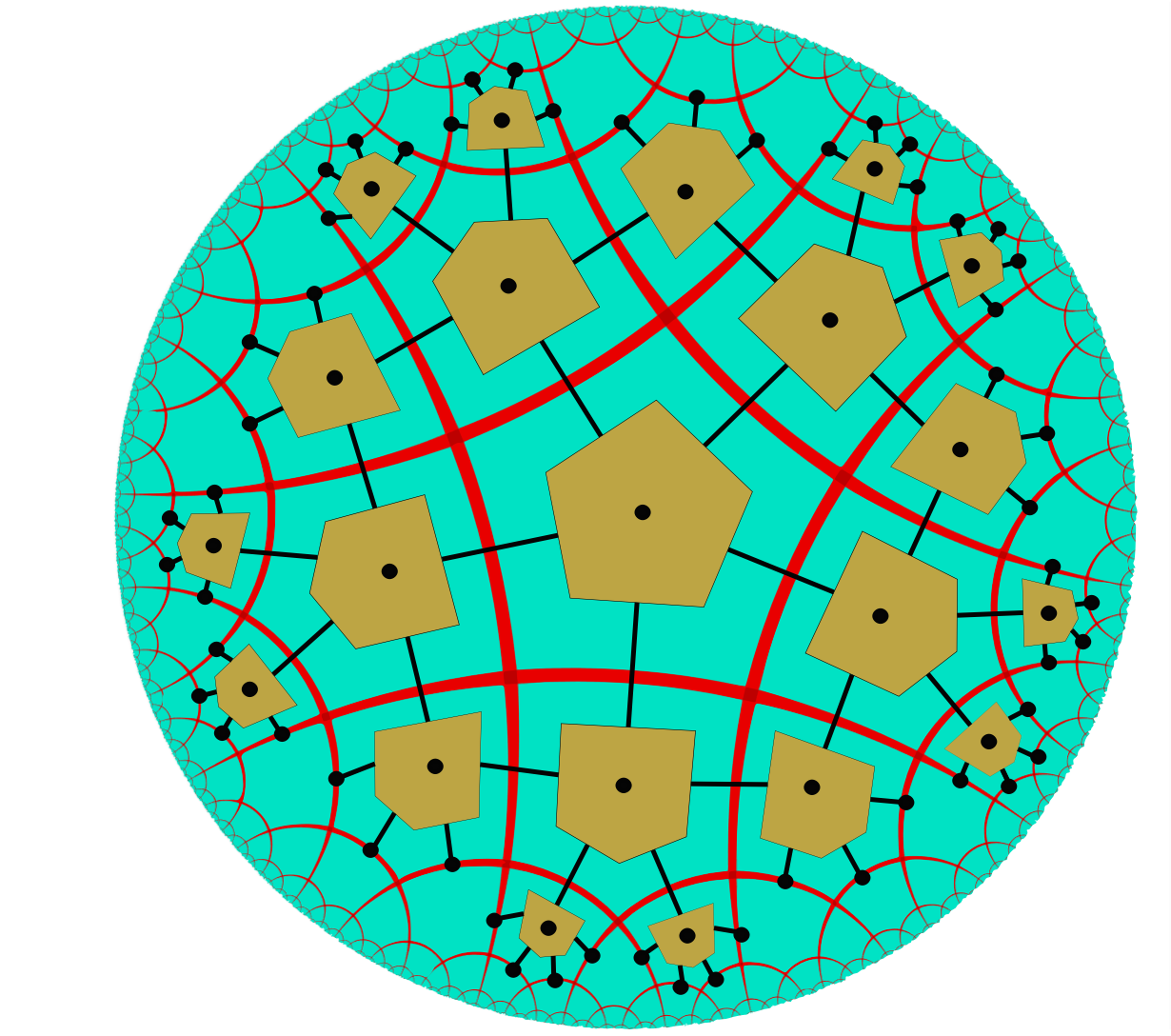}
\caption{Tensor network of the HaPPY code superimposed on the tesselation of a negatively curved space, following \cite{Pastawski_2015}. The network is truncated at finite depth for ease of drawing.\footnote{The underlying tiling was prepared using \cite{KT}}}
\label{fig:tesselation}
\end{figure}

In particular, we look for $[[2m,0]]_p$ stabilizer graph states, where $m$ is a positive integer and $p$ is prime, that satisfy two conditions. First, they must be absolutely maximally entangled (AME) \cite{Helwig_2012,helwig2013absolutelymaximallyentangledqudit,helwig2013absolutelymaximallyentangledstates,Goyeneche_2015,MMES,HIGUCHI2000213,Huber_2017,Scott_2004}. An $n$-qudit absolutely maximally entangled (AME) state is $\lfloor \frac{n}{2} \rfloor$-uniform \cite{Scott_2004, PhysRevA.90.022316}. An $n$-qudit AME state is a $[[n,0,\lfloor\frac{n}{2}\rfloor+1]]$ code \cite{Scott_2004,Huber2020quantumcodesof} and the $[[n-k,k]]$ code constructed using the procedure mentioned in Section \ref{subsec:SsSc} has distance $\lfloor\frac{n}{2}\rfloor+1-k$ \cite{Huber2020quantumcodesof,QWE}. The AME condition is imposed so that the state is a perfect tensor (See Section~\ref{subsec:Rbo}). The tensor network constructed from perfect tensors with $2m$ legs (1 leg in the bulk and $2m-1$ legs on the sides), arranged on a tiling of a negatively curved space, approximately satisfy the Ryu-Takayanagi formula \cite{approxRT} and the operator pushing criterion required for the reconstruction of bulk operators on the boundary.  Second, the codewords of the associated $[[2m-1,1]]_p$ code which is obtained by promoting the first qudit to a logical input are invariant under cyclic permutations of the physical qudits. While this condition is not necessary for the reconstruction properties expected in a holographic code, it ensures that the symmetry of the underlying tiling that mimics the highly symmetric AdS space in a discrete manner, is reflected in the tensor network built using these states. The tensor network is prepared by contracting the legs of the individual tensors such that it is dual to a uniform tiling or graph of a negatively curved space(See Fig. \ref{fig:tesselation}). This tensor network is a larger quantum error correcting code where the bulk legs denote the bulk degrees of freedom or the logical input whereas the boundary legs denote the boundary degrees of freedom of the physical qudits. The $[[5,1,3]]$ code, which is the building block of the HaPPY code, obeys both these properties. The $[[5,1,3]]$ code can be visually represented as a regular pentagon (see Fig. \ref{fig:pentagon}). 
Such a stabilizer code can be used to construct a tensor network by contracting the legs of tensors, which is itself a larger stabilizer error correcting code from the bulk legs (logical qudits) to the boundary legs (physical qudits). This is a consequence of the fact that contracting legs of stabilizer states gives a stabilizer state \cite{AnglesMunn}. Furthermore we get a valid encoding isometry from the bulk legs to boundary legs as a result of choosing an appropriate tiling of the negatively curved space. \cite{Pastawski_2015}.\par 
When the $[[n,0]]_p$ stabilizer state is a graph state, the corresponding $[[n-1,1]]_p$ code is a graph code~\cite{Schlingemann_2001,schlingemann2001stabilizercodesrealizedgraph,Grasslll,hwang2015relationgraphcodegraph,cafaro2014schemeconstructinggraphsassociated,Hu_2008,Cross_2009,yu2007graphicalquantumerrorcorrectingcodes,Looi_2008,AnglesMunn}. 
We derive necessary and sufficient conditions for such graph states such that the codewords of the corresponding code are invariant under cyclic permutations of the physical qudits. Quantum codes whose code subspace is invariant under cyclic permutations of the physical qudits have been studied previously \cite{dutta2010quantumcycliccode, Grassl_2000}, as have codes whose codewords are individually invariant under the full symmetric group of all qudit permutations \cite{pollatsek2004permutationallyinvariantcodesquantum}. Here we investigate codes where the codewords are invariant under only cyclic permutations. This result might prove useful in quantum error correction and other areas of quantum information as well; particularly multipartite tasks involving $n$ parties which will benefit from a symmetry between $n-1$ parties \cite{sudevan2024majorityagreedkeydistributionusing}. The necessary and sufficient AME condition for graph states was derived in~\cite{helwig2013absolutelymaximallyentangledqudit}. We too derive it using an alternate approach. Our procedure is based on the stabilizer structure of the graph states and is mentioned for qubits in~\cite{Fattal}, and the procedure may be extended to qudits. We carry it out explicitly for qudits of prime dimension. \par
Combining these results, we implement a simple algorithm using Python. For input parameters $m$ and $p$, the Python code searches for the possible $2m$-qudit graph states and gives a list of adjacency matrices of graph states which satisfy both conditions. Using such states it is possible to construct a perfect tensor network model of holography similar to the HaPPY code. We run the code for certain values of $m$ and $p$ and find that the states which satisfy both these conditions are highly selective. We prove analytically that for $2m=4$, $8$, $10$, and $12$ no such graph state exists irrespective of the local prime dimension of qudits. For $2m=6$ we show analytically that for each prime $p$, there exist graph states. For qubits, we find two such graph states, both of which are local Clifford equivalent to the 6 qubit stabilizer states corresponding to the $[[5,1,3]]$ qubit code. For qudits, the corresponding error correcting codes are the qudit graph versions of the qubit $[[5,1,3]]$ code. Using the code we find graph states for $2m=14$ and $2m=18$, with local prime dimension $5\leq p\leq11$. Graph states with greater local prime dimensions satisfying both these properties are likely to exist. Quantum codes corresponding to 6 qudit, 14 qudit and 18 qudit AME states have been reported for certain local dimensions in \cite{1417}. For $2m=16$ we searched for values of $p$ ranging from 2 to 11 but failed to find any states. We ran the code for higher values of $m$ as well but failed to find any graph states. For bigger values of $m$, the range of $p$ had to be reduced in order for the code to run within a reasonable time frame.\par
Reinterpreting the $2m=14$ and $2m=18$ qudit graph states as $[[2m-1,1]]$ codes, we then construct two families of holographic codes, and study their properties. The side legs of the $[[2m-1,1]]$ codes which represent the physical qudits are contracted to create a tensor network according to the underlying tiling. For the tensor network built using $[[13,1]]$ code, we use $\{13,4\}$ as the underlying tiling and for the $[[17,1]]$ code, we use $\{17,4\}$ as the underlying tiling. These tilings cover the negatively curved space \cite{maurice2009newsplittingalgorithmicstudy,keller2011curvature} and the resulting tensor network is a valid error correcting isometry from the bulk legs to the boundary legs \cite{Pastawski_2015}. We name the family of holographic codes constructed by using one of the identified graph states for $2m=14$ as the building block the 13-sided family. Likewise the family of holographic states constructed by using one of the identified $2m=18$ graph states as the building block is named the 17-sided family. We then study some of the properties of these two families of holographic codes and compare them to the HaPPY code. These properties depend only on the value of $m$ and the tiling which the tensor network is dual to. They are independent of the local qudit dimension of the graph states which are the building block and the graph states themselves as long as they are AME. Thus we study the properties of the 13-sided family and 17-sided family with representative tensor networks called the 13-sided code and the 17-sided code respectively. For the identified 6 qudit states, the tensor network is identical to the HaPPY code tensor network.  We study the rate of the code, ratio of connected boundary qudits required to reconstruct a central bulk qudit in the best and worst cases, and compare them to the HaPPY code. The rates of the code for the 13-sided and 17-sided case are lower than the HaPPY code, signifying better error correction capabilities and better protection against erasure errors. We show that these two codes perform better than the HaPPY code and a modified pentagon-hexagon HaPPY code in terms of reconstruction from a connected boundary region. We show that in the worst case, for the 13-sided code and 17-sided code, the ratio of the connected boundary region required to reconstruct an operator acting on the central bulk qudit to the total boundary is closer to the lower bound 0.5 as compared to the HaPPY code \cite{Pastawski_2015, Almheiri_2015}. Furthermore in the best case the gap between the two ratios is also smaller than the HaPPY code signifying less dependence on the boundary location. In the HaPPY code, erasure of 4 specific boundary qubits always prevented the greedy algorithm from reaching the central bulk qubit irrespective of the number of layers. We prove that no such defects exist for the 13-sided code and the 17-sided code. We also show the existence of an erasure threshold which makes these codes good models of holography. The existence of erasure threshold tells us that greedy algorithm applied collectively to several small disconnected patches on the boundary can reach deep inside the bulk as opposed to applying the greedy algorithm on each patch individually.    \par 
The paper is organized as follows. In Sec.~\ref{subsec:SsSc}, we review stabilizer codes and study how to prepare $[[n,0]]$ stabilizer state given a $[[n-k,k]]$ stabilizer code and vice-versa. In section \ref{subsec:Ags} the necessary and sufficient condition for AME graph states is reviewed and an alternate proof is given. In Sec.~\ref{subsec:Cecc}, we derive the cyclic invariance condition. In section \ref{subsec:Phc} the conditions in the previous two subsections are combined to find the possible graph states which can be used to create a perfect tensor network model of holography. In section \ref{sec:chec}, two families of holographic codes are prepared using the identified qudit graph states and their rate is studied. In section \ref{subsec:Rbo} the bulk operator reconstruction and the greedy algorithm is briefly described. It is explained in more detail in \cite{Pastawski_2015,harlow2018tasilecturesemergencebulk}. Then the connected reconstruction of bulk operators is studied for the families of holographic code and compared with the HaPPY code. In section \ref{sec:ET}, reconstruction from disconnected boundary region is discussed and the existence of erasure threshold for these families is proven.

\section{Stabilizer state and Stabilizer code and their interconversion}
        \label{subsec:SsSc}
   
Consider a $[[n,k]]_p$ quantum error-correcting code that encodes $k$ logical qudits into $n$ physical qudits of dimension $p$. This code is a stabilizer error-correcting code if and only if the code subspace is the simultaneous +1 eigenspace of an abelian subgroup $S$ of the $n$-qudit Pauli group $\mathcal{P}_{n}$ such that $\omega \mathds{I}$, where $\omega$ is the primitive $p$-th root of unity, is not in the subgroup. This subgroup is called the stabilizer subgroup \cite{article,Nielsen:2012yss}. The stabilizer formalism also describes the logical Pauli operators acting on the logical qudits. For qudits of prime dimension $p$ where $\omega$ is the primitive $p$-th root of unity, the Pauli operators X and Z are defined as \cite{1999,Hostens_2005,article}:
    \begin{equation}
        \label{eq:0}
        \begin{aligned}
            X&=\sum_{j=0}^{p-1}\vert j+1\rangle\langle j\vert\\
            Z&=\sum_{j=0}^{p-1}\omega^j\vert j\rangle\langle j\vert
        \end{aligned}
    \end{equation}
    The logical $\overline{X}_i$, and $\overline{Z}_i$ acting on the larger Hilbert space $\mathcal{H}^{\otimes n}$, where $\mathcal{H}\cong\mathds{C}^p$, transform the logical qudits in a similar manner. The logical Pauli operators are distinct equivalence classes in the quotient set $C_{P_n}(S)/S$ \cite{gottesman1997stabilizercodesquantumerror,1999} where $C_{P_n}(S)$ is the centralizer of $S$ in the Pauli group $\mathcal{P}_n$. \par
   An important result relating the number of independent stabilizer generators of the stabilizer group of an $[[n,k]]_p$ code is given in \cite{Gheorghiu_2014}. It was shown that an $n$-qudit stabilizer quantum error-correcting code of $p$-dimensional qudits encodes $k$ qudits in $n$ qudits if and only if the stabilizer subgroup is an abelian subgroup of $\mathcal{P}_{n}$ such that $\omega \mathds{I}$ is not in the subgroup, and has $(n-k)$ independent stabilizer generators. The same result was proven for qubits in  \cite{Nielsen:2012yss} and can be generalized to qudits of prime dimension. Hence an $n$-qudit stabilizer state or a $[[n,0]]_p$ stabilizer code has $n$ stabilizer generators. Let $g_1$, $g_2$, $\ldots$, $g_n$ be the $n$ independent stabilizer generators and let $S=\left\langle g_1, \ldots, g_n\right\rangle$ be the stabilizer subgroup. 
   For a stabilizer state with $n$ qudits of prime dimension $p$ or an $[[n,0]]_p$ stabilizer code, with a stabilizer subgroup $S=\left\langle g_1, \ldots, g_n\right\rangle$, the normalized density matrix is \cite{Gheorghiu_2014, Fattal}: \begin{equation}
   \label{eq:stabtodens}
            \rho=\frac{1}{p^n}\sum_{s\in S}s=\frac{1}{p^n}\prod_{i=1}^n\Big(\sum_{k=0}^{p-1}  g_i^k\Big)
        \end{equation}
The stabilizer generators of an $[[n,k]]$ code can also be represented using an $(n-k)\times (2n)$ matrix called the check matrix. 
        If the $i-th$ stabilizer generator of the group $S=\left\langle g_1, \ldots, g_{n-k}\right\rangle$ is $g_i=\omega^{c_i}X^{\textbf{a$_i$}}Z^{\textbf{b$_i$}}$ where \textbf{a$_i$} and \textbf{b$_i$} are strings of length $n$ over $\mathds{Z}_p$, then the check matrix \cite{Nielsen:2012yss} is:  
    \begin{equation}
    \label{eq:genmat}
M=\left(\begin{array}{c|c}
\mathbf{a}_1 & \mathbf{b}_1 \\
\vdots & \vdots\\
\mathbf{a}_{\mathbf{n-k}} & \mathbf{b}_{\mathbf{n-k}}
\end{array}\right) .
\end{equation}
Sometimes an additional column denoting the power of $\omega$ is added when writing the check matrix.\par
Given an $[[n-1,1]]_p$ qudit code, one can naturally create an $[[n,0]]_p$ qudit code or an $n$-qudit state. Let the encoding be given by the isometry \footnote{An isometry $U$ is a transformation between inner product spaces which preserves the inner product.}
\begin{equation} \label{eq:1}
U:\quad \vert j \rangle \rightarrow \vert \overline{j}\rangle
\end{equation}Here $j\in[0,p-1]$ and $\vert \overline{j}\rangle$ is an $(n-1)$ qudit state. Then the corresponding $[[n,0]]_p$ stabilizer state is: 
\begin{equation}\label{eq:2}
        \vert\phi\rangle=\sum_{j=0}^{p-1}\vert j\rangle\vert\overline{j}\rangle
\end{equation}
    Similar procedure works while constructing a $[[n,0]]_p$ qudit code from a $[[n-k,k]]_p$ qudit code. The converse process gives an isometry if all $\vert \overline{j}\rangle$ are orthogonal. Hence, given an $n$-qudit state $|\phi\rangle$, one can construct an isometry $U$ from the $k$ qudits to the rest of the $n-k$ qudits if state $\vert \phi\rangle$ is maximally entangled across that bipartition. This poses no difficulty, since in this article we consider $\vert \phi \rangle$ to be a graph state that is absolutely maximally entangled (see Section \ref{subsec:Ags}). \par 
    If the code is a stabilizer code, one can straightforwardly construct the stabilizers of the $[[n,0]]_p$ qudit code from the stabilizers of the $[[n-1,1]]_p$ qudit code \cite{codetostate,approxRT}.
    Let $S_1$, $S_2$, \ldots, $S_{n-2}$ be the stabilizer generators of the $[[n-1,1]]_p$ code, let $\overline{X}$ and $\overline{Z}$ denote the logical Pauli X and Z operators, respectively. Then the stabilizer generators of the $[[n,0]]_p$ stabilizer state $\vert \phi \rangle$ are: \begin{equation}
            \label{eq:3}
            \begin{aligned}
                S_1'=&\mathds{I}\otimes S_1\\
                S_2'=&\mathds{I}\otimes S_2\\
                ....\\
                S_{n-2}'=&\mathds{I}\otimes S_{n-2}\\
                S_{n-1}'=&X\otimes \overline{X}\\
                S_{n}'=&Z\otimes \overline{Z}^{-1}\\
            \end{aligned}
        \end{equation} 
    This can be seen by noting that the stabilizers $S_1'$,  $S_2'$, $\ldots$, $S_n'$ are $n$ independent commuting stabilizers of the $[[n,0]]_p$ state $\vert \phi \rangle$ given in Eq. (\ref{eq:2}).
    Given the stabilizer generators $S_1'$, $S_2'$, ..., $S_{n}'$ of an $[[n,0]]_p$ state $\vert \phi \rangle$, it is also possible to find the stabilizer generators of the $[[n-1,1]]_p$ code. This is done by multiplying the stabilizer generators among themselves to bring them to the form of Eq. (\ref{eq:3}). Now it is clear that  $S_1$, $S_2$, \ldots, $S_{n-2}$ are $(n-2)$ independent stabilizers of the $[[n-1,1]]$ code; $\overline{X}$ and $\overline{Z}$ are the logical Pauli operators.  \par

\section{Graph States and the AME condition}
    \label{subsec:Ags}
    Graph states are a subset of stabilizer states that can be uniquely represented by a graph. Here we consider an $n$-qudit graph state where each qudit has a prime dimension $p$ \cite{bahramgiri2007graphstatesactionlocal,Gaeta_2015,Keet_2010}. Each node of the graph represents a qudit and an edge connecting two nodes denotes an entangling operation between the two qudits. Given a graph with $n$ nodes, one can prepare a matrix called the adjacency matrix $A\in \mathds{Z}_p^{n \times n}$. If the edge connecting the $i-th$ node and the $j-th$ node has weight of $k$, then the $A_{ij}$ and $A_{ji}$ entries of the matrix will be $k$.  It is clear that the edge weight $k$ satisfies $0\leq k<p$, where $p$ is the qudit dimension. The diagonal entries of $A$ are 0 by definition. Given an adjacency matrix $A$, one can find the quantum state $\vert G \rangle$ associated with the graph G. There are two equivalent ways of doing this.
        In the first method, for an adjacency matrix A, the corresponding check matrix is \begin{equation}
        \label{eq:adj}
            \left(\begin{array}{c|c}
                \mathds{I} &  A\\
            \end{array}\right). 
        \end{equation}

    Using Eqs. (\ref{eq:stabtodens}) and (\ref{eq:genmat}), one can construct the density matrix. The second method described in \cite{helwig2013absolutelymaximallyentangledqudit} constructs $\vert G\rangle$ from the adjacency matrix A.
    For a graph G with $n$ vertices and adjacency matrix $A \in \mathds{Z}_p^{n \times n}$, where $p$ is prime, we define the corresponding graph state $|G\rangle \in \mathcal{H}^{\otimes n}$, $\mathcal{H} \cong \mathds{C}^p$ as

\begin{equation}
\label{eq:graph}
    |G\rangle=\prod_{i < j} \mathrm{CZ}_{i j}^{A_{i j}}|\overline{0}\rangle^{\otimes n} 
\end{equation}
Here $|\overline{0}\rangle=\frac{1}{\sqrt{p}}\sum_{i=0}^{p-1} |i\rangle$ and 
\begin{equation}
\label{eq:controlz}
\mathrm{CZ}_{i j}=\sum_{k=0}^{p-1}|k\rangle\langle k|_i \otimes Z_j^k=\sum_{k, l=0}^{p-1} \omega^{k l} | k\rangle\langle k|_i \otimes | l\rangle\langle l|_j
\end{equation}
There is a one-to-one correspondence between a graph (whose vertices are labeled, i.e., the qudit location is preassigned), its adjacency matrix $A$ and the graph state $\vert G\rangle$. 
\par    For our case, we specifically need to find graph states which are absolutely maximally entangled. 
\begin{definition}
\label{def:amegrph}(following \cite{helwig2013absolutelymaximallyentangledqudit})
    An $n$-qudit state $|\Phi\rangle \in \bigotimes_{i=1}^n\mathcal{H}$ where the $i-th$ qudit is associated with the Hilbert space $\mathcal{H}\cong \mathds{C}^p$, is called absolutely maximally entangled or AME if it is maximally entangled across every possible bipartition of the $n$ qudits. Concretely, let $P=\{1,2,\ldots,n\}$ denote the index set of the qudits, split into any two disjoint blocks $B$ and $C$ with $B\cup C=P$ such that $l=|B| \leq|C|=n-l$. The AME state $|\Phi \rangle$ can then be written as
    \begin{equation}
 \label{eq:AME}
     |\Phi\rangle=\frac{1}{\sqrt{p^l}} \sum_{k \in \mathds{Z}_p^l}\left|k_1\right\rangle_{B_1} \cdots\left|k_l\right\rangle_{B_l}|\phi(k)\rangle_C,
 \end{equation}
 where the vectors $\{|\phi(k)\rangle\}_{k\in\mathds{Z}_p^l}$ form an orthonormal set in $\mathcal{H}_C$. Here $k=(k_1,k_2,\ldots,k_l)$. Equivalently, the reduced state on $B$, i.e., $tr_C(|\Phi\rangle\langle\Phi|)$, is maximally mixed. 
     
\end{definition}

We can determine whether the graph state is absolutely maximally entangled using the theorem mentioned in \cite{helwig2013absolutelymaximallyentangledqudit}. Note that to verify if a state is absolutely maximally entangled, it suffices to check the maximal entanglement for all bipartitions with $|B|=\left\lfloor\frac{n}{2}\right\rfloor$, as the maximal entanglement for smaller bipartitions follows immediately, since any partial trace of a maximally mixed state remains maximally mixed in the smaller Hilbert space.
\par
Now we will present the necessary and sufficient condition proven in \cite{helwig2013absolutelymaximallyentangledqudit} for a graph state $|G\rangle \in \mathcal{H}^{\otimes n}$, $\mathcal{H} \cong \mathds{C}^p$ to be absolutely maximally entangled and explore an alternate proof along the lines of the qubit argument of \cite{Fattal}.
    \begin{theorem}
    \label{theorem:AMEgraphog}
    Let $|G\rangle \in \bigotimes_{i=1}^n \mathcal{H}_i$, $\mathcal{H}\cong \mathds{C}^p$, be a graph state with adjacency matrix $A\in \mathds{Z}_p^{n\times n}$, where $p$ is prime. Let $P=\{1,2,\ldots,n\}$ denote the index set of the qudits, split into any two disjoint blocks $B$ and $C$ with $B\cup C=P$ such that $l=|B| \leq|C|=n-l$, and let $M_{BC}\in \mathds{Z}_p^{l \times (n-l)}$ be the submatrix of $A$ with rows indexed by $B$ and columns indexed by $C$. Then $|G\rangle$ is maximally entangled across the bipartition $(B,C)$ if and only if $M_{BC}$ has full row rank over $\mathds{Z}_p$, i.e., the rows of $M_{BC}$ are linearly independent in $\mathds{Z}_p^{n-l}$ over $\mathds{Z}_p$. Consequently, $|G\rangle$ is AME if and only if for every possible bipartition with $|B|=\lfloor\frac{n}{2}\rfloor$, $M_{BC}$ has full row rank.
\end{theorem}
\begin{proof} Suppose that the graph state$|G\rangle \in \bigotimes_{i=1}^n \mathcal{H}_i$, $\mathcal{H}\cong \mathds{C}^p$, with adjacency matrix $A\in \mathds{Z}_p^{n\times n}$, where $p$ is prime, is maximally entangled across a bipartition $(B,C)$, such that $|B|=l \leq |C|=n-l$.  Let $M_{BC}\in \mathds{Z}_p^{l \times (n-l)}$ be the submatrix corresponding to the bipartition $(B,C)$. Relabeling the qudits permutes the rows and columns of $A$ by the same permutation, and the entanglement across the permuted bipartition $(B,C)$ and the rank of $M_{BC}$ remain unchanged. Hence, we may assume without loss of generality that $B=\{1,\dots,l\}$, $C=\{l+1,\ldots,n\}$. The reduced density matrix $\rho_B$ will then be maximally mixed.
\begin{equation}
\label{eq:maxmix}
    \rho_B=tr_C(|G\rangle \langle G|)= \frac{1}{p^l}\mathds{I}^{\otimes l}
\end{equation}
From Eq. (\ref{eq:stabtodens}) it is clear that on partial tracing, all terms other than the trivial $\mathds{I}^{\otimes n}$ have to vanish in order for Eq. (\ref{eq:maxmix}) to be true.
From Eqs. (\ref{eq:genmat} and \ref{eq:adj}) the stabilizer generators of a graph state are
\begin{equation}
    \label{eq:gengraph}
    \{g_i=X_i \bigotimes_{k=1}^n Z_k^{A_{ik}}\}_{i=1}^n
\end{equation}
Observe that for each qudit of the graph state there exists a unique stabilizer generator with Pauli $X$ acting on that particular qudit. For example $g_k$ is the only stabilizer generator in $S$ for which $X$ acts on the $k-th$ qudit. Hence each nontrivial term in the expansion of Eq. (\ref{eq:stabtodens}) will always have at least one Pauli $X^k$ operator or its non-trivial power in its tensor product. \par Now rewrite the expansion of the density matrix of the stabilizer state given in Eq. (\ref{eq:stabtodens}) in the following manner. 
For $\mathbf{a} \in \mathds{Z}_p^n$, write $\mathbf{a} = (\mathbf{a}_B, \mathbf{a}_C)$ where 
$\mathbf{a}_B = (a_1,\ldots,a_l)$ and $\mathbf{a}_C = (a_{l+1},\ldots,a_n)$. 
The density matrix can then be expanded as

\begin{equation}
    \label{eq:derivationdens}
\begin{aligned}
    \rho &= \frac{1}{p^n}(\sum_{\mathbf{a}\in \mathds{Z}_p^n}\prod_{i=1}^n g_i^{a_i})\\ 
    &=\frac{1}{p^n}\left(
        \mathds{I}^{\otimes n}
        \;+\; \underbrace{\sum_{\substack{\mathbf{a} \in \mathds{Z}_p^n \\ \mathbf{a}_C \neq 0}} \prod_{i=1}^n g_i^{a_i}}_{\text{(Group I)}}\;+ \underbrace{\sum_{\substack{\mathbf{a}_B \in \mathds{Z}_p^l \setminus \{0\} \\ \mathbf{a}_C = 0}} \prod_{i=1}^n g_i^{a_i}}_{\text{(Group II)}}
    \right)
\end{aligned}
\end{equation}
Consider the terms in (Group I). For each term in the summation, at least one generator from the set $\{g_{l+1},\ldots g_n\}$ or equivalently the stabilizer generators corresponding to the rows $l+1$ to $n$ of the check matrix has non-zero power. Hence, for each term in this group there will exist at least one Pauli $X$ or its non-trivial power acting on one of the qudits in $C$. Since they are traceless, these terms will always vanish on performing partial trace over the qudits indexed by $C$.\par
Now consider the terms in (Group II). For each term in the summation, all generators from the set $\{g_{l+1},\ldots g_n\}$ or equivalently the stabilizer generators corresponding to the rows $l+1$ to $n$ of the check matrix have power 0. These terms have nontrivial power for generators only from the set $\{g_1,\ldots,g_l\}$. From the stabilizer generators of a graph state (See Eq. (\ref{eq:gengraph})) or equivalently the check matrix of a graph state (See Eq. (\ref{eq:adj})), observe that none of these terms will contain a Pauli $X$ or its non trivial power acting on the qudits indexed by $C$. Since the reduced density matrix $\rho_B$ should be maximally mixed, i.e., $\rho_B=\frac{1}{p^l}\mathds{I}^{\otimes l}$, each term in this group must also vanish after performing partial trace over the qudits indexed by $C$. Hence no term in this group should be of the form
\begin{equation}
    P_B\otimes \mathds{I}_C
 \end{equation} where $P_B$ is a nontrivial Pauli string acting on qudits indexed by $B$. Therefore, since Pauli matrices are traceless, there must be at least one Pauli $Z$ or its non-trivial power acting on the qudits indexed by $C$. Equivalently for any non-trivial linear combination of rows $1$ to $l$ of the check matrix over $\mathds{Z}_p$, numbers in column $n+l+1$ to $2n$ cannot be all 0. Equivalently, from Eq. (\ref{eq:adj}), for any non-trivial linear combination of rows $1$ to $l$ of the adjacency matrix $A$, numbers in column $l+1$ to $n$ cannot be all 0. This means that the submatrix $M_{BC}$ formed by columns $l+1$ to $n$ and rows $1$ to $l$ of the adjacency matrix $A$ has to have full row rank over $\mathds{Z}_p$. Thus the rows of $M_{BC}$ have to be linearly independent in $\mathds{Z}_p^{n-l}$. Hence we have proven one direction of the theorem. \par  To prove the converse, we follow the exact argument in the reverse direction. Suppose the submatrix $M_{BC}$ has full row rank. On performing partial trace of the density matrix, the terms in (Group I) will vanish because there will always be a Pauli $X$ acting on one of the qudits indexed by $C$. Since the rows of the submatrix $M_{BC}$ are linearly independent in $\mathds{Z}_p^{n-l}$ over $\mathds{Z}_p$, for each term in (Group II), there will be a Pauli $Z$ or its non trivial power acting on a qudit indexed by $C$. Hence after partial trace only the trivial term, i.e., $\mathds{I}^{\otimes n}$ survives, yielding the maximally mixed reduced density matrix $\rho_B=\frac{1}{p^l}\mathds{I}^{\otimes l}$. Therefore the graph state $|G\rangle$ is maximally entangled across the bipartition $(B,C)$.\par
AME states are maximally entangled across any bipartition. As noted previously, this is equivalent to the state being maximally entangled across any bipartition such that $|B|=l=\lfloor \frac{n}{2} \rfloor$. Therefore, $|G\rangle$ will be AME if and only if, for all bipartitions $B$ and $C$, where $|B|=\lfloor\frac{n}{2}\rfloor$, the corresponding submatrix $M_{BC}$ is full row rank over $\mathds{Z}_p$.
\end{proof}
    \section{Cyclic permutation invariant error-correcting codes}
    \label{subsec:Cecc}
We now derive the necessary and sufficient conditions on the structure of graph states with $n$ qudits of prime dimension $p$ such that code subspace elements of the corresponding $[[n-1,1]]_p$ code are invariant under cyclic permutation. Note that this condition applies when the first qudit of the graph state, which serves as the input to the encoding map, is not isolated (i.e., not separable from the rest of the graph state); otherwise the encoding map will not be an isometry, as discussed in Section (\ref{subsec:SsSc}). In other words, in the graph state, the vertex corresponding to the physical qudit should not be isolated, in order for the map to constitute a valid encoding isometry.
\begin{theorem}
\label{theorem:1}
    For a graph state $|G\rangle\in \mathcal{H}^{\otimes n}$, $\mathcal{H} \cong \mathds{C}^p$ with $n$ qudits of prime dimension $p$, and adjacency matrix $A$, the code subspace elements of the $[[n-1,1]]_p$ error-correcting code with the first qudit as the input qudit, are invariant under cyclic permutations if and only if
\begin{equation}
\begin{aligned}
\label{eq:cyclic}
    &A_{1,2}=A_{1,3}=\cdots= A_{1,n}\neq 0 \\
&A_{i, j}=A_{i+1, j+1} \text{ such that } i\text{, }j\in \{2,3,...,n\}
\end{aligned}
\end{equation}
Here we define n+1=2.
The reason for $A_{1,j}\neq 0$ is to ensure that the first node is not isolated in the graph; otherwise, it won't be possible to construct an isometry from the first qudit to the remaining $(n-1)$ qudits.
\end{theorem}

    Using the cyclic index convention $n+1=2$, $A_{2,3}=A_{3,4}=\ldots=A_{n-1,n}=A_{n,2}$. By the symmetry of $A$, we get $A_{n,2}=A_{2,n}$. Hence we get $A_{2,3}=A_{2,n}$. Similarly, using the symmetry of A, one can show that $A_{2,k}=A_{2,n-k+3}$ for $k\geq3$. 
 Using this, we can construct the second row of the adjacency matrix and subsequently construct the full adjacency matrix using Eq. (\ref{eq:cyclic}). For example, the upper triangular part of the adjacency matrix of a general graph state with 6 qudits of prime dimension $p$, satisfying Theorem  $\ref{theorem:1}$, 
takes the form:

\begin{equation}
\label{eq:6qudit}
    \left(\begin{array}{cccccc}
0 & a & a&a&a&a\\ a&0&b_1&b_2&b_2&b_1 \\a&b_1&0&b_1&b_2&b_2\\a&b_2&b_1&0&b_1&b_2\\a&b_2&b_2&b_1&0&b_1\\a&b_1&b_2&b_2&b_1&0
\end{array}\right)
\text{where } a\text{, }b_1\text{, }b_2\in\mathds{Z}_p\text{, and }a\neq 0
\end{equation}
For a graph state with even number of qudits, i.e, $n=2m$ qudits satisfying Theorem  $\ref{theorem:1}$, the adjacency matrix takes the form
\newcommand{\vdotrows}[2][-15pt]{%
  \multirow{#2}{*}{%
    \vbox {%
      \baselineskip = \dimexpr 2pt\relax 
      \multiply\baselineskip by #2\relax
      \advance\baselineskip by 2pt\relax
      \lineskiplimit = 0pt\relax
      \kern 6pt\relax
      \vskip #1\relax%
      \hbox {.}\hbox {.}\hbox {.}\hbox {.}\hbox {.}\hbox {.}}%
  }%
}
\newcommand{\ddotrows}[2][-15pt]{%
  \multirow{#2}{*}{%
    \vbox{%
      \baselineskip=\dimexpr 2pt\relax
      \multiply\baselineskip by #2\relax
      \advance\baselineskip by 2pt\relax
      \lineskiplimit=0pt\relax
      \kern 6pt\relax
      \vskip #1\relax
      \hbox to 1em{\hskip -0.75em .\hfil }%
      \hbox to 1em{\hskip 0em .\hfil}%
      \hbox to 1em{\hskip 0.75em .\hfil}%
      \hbox to 1em{\hskip 1.5em .\hfil}%
      \hbox to 1em{\hskip 2.25em .\hfil}%
      \hbox to 1em{\hskip 3em .\hfil}%
    }%
  }%
}
\begin{equation}
\label{eq:2mqudit}
    \left(\begin{array}{cccccccccccc}
0 & a &a  &\multicolumn{6}{c}{\overset{2m}{\cdots\cdots}} & a&                        a&a\\ 
a & 0 &b_1&b_2&\multicolumn{2}{c}{\cdots}&b_{m-1}&b_{m-1}&\multicolumn{2}{c}{\cdots}&b_2&b_1 \\
a&b_1&0&b_1&b_2&\multicolumn{2}{c}{\cdots}&b_{m-1}&b_{m-1}&\multicolumn{2}{c}{\cdots}&b_2\\
\vdotrows[1pt]{2}&\vdotrows[1pt]{2}&&\ddotrows[1pt]{2}&\ddotrows[1pt]{2}&\ddotrows[1pt]{2}&&&\ddotrows[1pt]{2}&&\vdotrows[1pt]{2}&\vdotrows[1pt]{2}\\
&&&&&&&&&&&\\
&&&&&&&&&&&\\
&&&&&&&&&&&\\

\vdotrows[1pt]{2}&\vdotrows[1pt]{2}&&\ddotrows[1pt]{2}&&\ddotrows[1pt]{2}&\ddotrows[1pt]{2}&\ddotrows[1pt]{2}&&&\vdotrows[1pt]{2}&\vdotrows[1pt]{2}\\
&&&&&&&&&&&\\
&&&&&&&&&&&\\
&&&&&&&&&&&\\

a&b_2&\multicolumn{2}{c}{\cdots}&b_{m-1}&b_{m-1}&\multicolumn{2}{c}{\cdots}&b_2&b_1&0&b_1\\
a&b_{1}&b_2&\multicolumn{2}{c}{\cdots}&b_{m-1}&b_{m-1}&\multicolumn{2}{c}{\cdots}&b_2&b_1&0\\

\end{array}\right)
\end{equation}
where $a,\, b_1,\, b_2,\, \ldots,\, b_{m-1} \in \mathds{Z}_p$ and $a \neq 0$. \newline
This adjacency matrix has the bordered circulant form, discussed in classical coding theory \cite{GABORIT200285,circulantgrass}. It is clear that for $2m$ qudits, the adjacency matrix is uniquely determined by $m$ free parameters $a\in \{1,2,..,p-1\}$ and $b_1$,...,$b_{m-1}\in \mathds{Z}_p$. The parameter $a$, determines the first row and first column, while the row vector
\begin{equation}
    R = (b_1,\ b_2,\ \ldots,\ b_{m-1}) \in \mathds{Z}_p^{m-1}.
\end{equation}
determines the rest of the matrix. We refer to this vector as the generating vector. To see this structure reflected in the graph of a graph state, let us first construct the graph state for $n=2m=6$ qudits using the adjacency matrix above.

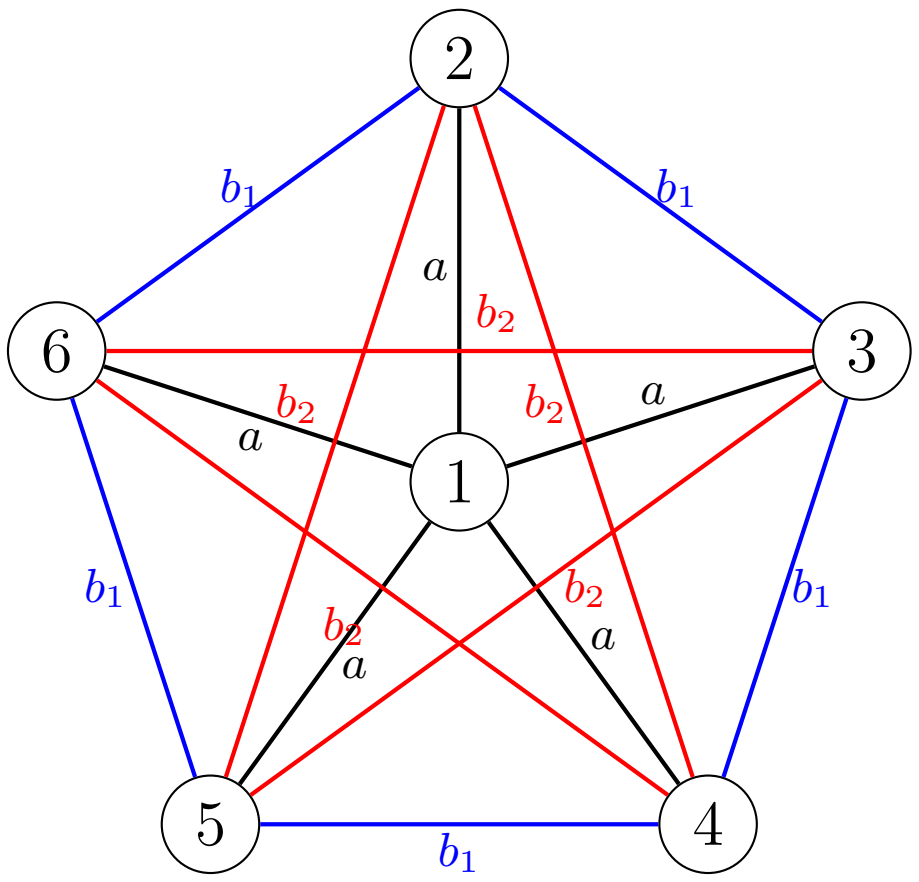
\begin{figure}[h]
    \centering
    \begin{tikzpicture}[
        every node/.style={circle, draw=black, fill=white, minimum size=0.01mm, font=\large},
        lbl/.style={draw=none, fill=none, font=\small, inner sep=1pt},
        scale=2
    ]

    \node (C) at (0,0) {$1$};

    \foreach \i/\angle in {1/90, 2/18, 3/-54, 4/-126, 5/162}{
        \node (\i) at (\angle:1.4) {$\the\numexpr\i+1$};
    }

    \foreach \i in {1,2,3,4,5}{
        \draw[thick] (C) -- (\i);
    }

    \foreach \i/\angle in {1/90, 2/18, 3/-54, 4/-126, 5/162}{
        \node[lbl] at ($0.5*(C)+0.5*(\i)+(\angle+90:0.08)$) {$a$};
    }

    \draw[thick, blue]   (1) -- node[lbl, above right=-2pt] {$b_1$} (2);
    \draw[thick, blue]   (2) -- node[lbl, right=-2pt]       {$b_1$} (3);
    \draw[thick, blue]   (3) -- node[lbl, below=-2pt]       {$b_1$} (4);
    \draw[thick, blue]   (4) -- node[lbl, left=-2pt]        {$b_1$} (5);
    \draw[thick, blue]   (5) -- node[lbl, above left=-2pt]  {$b_1$} (1);

    \draw[thick, red] (1) -- node[lbl, above left=2pt]  {$b_2$} (3);
    \draw[thick, red] (2) -- node[lbl, right=2pt]       {$b_2$} (4);
    \draw[thick, red] (3) -- node[lbl, below left=2pt]  {$b_2$} (5);
    \draw[thick, red] (4) -- node[lbl, above left=2pt]  {$b_2$} (1);
    \draw[thick, red] (5) -- node[lbl, above right=2pt] {$b_2$} (2);

    \end{tikzpicture}
    \caption{A 6-qudit graph state consisting of a central node connected to five satellite nodes arranged in a regular pentagon. The central node corresponds to the first qudit, which serves as the input to the associated error-correcting code. It is connected to each satellite node by an edge of weight $a$. Nearest-neighbor satellite connections (pentagon edges) have weight $b_1$ (blue), and next-nearest-neighbor connections have weight $b_2$ (red).}
    \label{fig:6qudit_graph_state}
\end{figure}
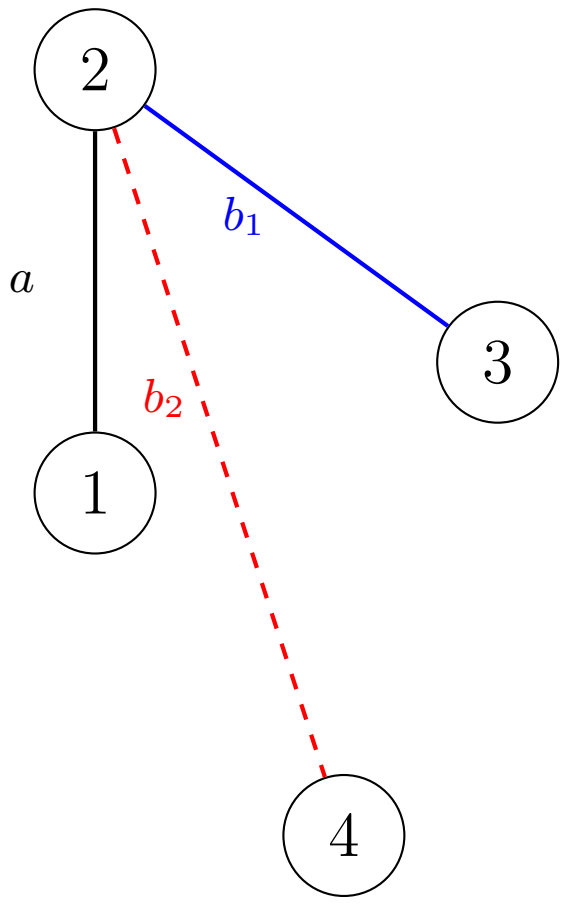
\begin{figure}[h]
    \centering
    \begin{tikzpicture}[
        every node/.style={circle, draw=black, fill=white, minimum size=8mm, font=\large},
        lbl/.style={draw=none, fill=none, font=\small, inner sep=1pt},
        dot/.style={draw=none, fill=none, font=\LARGE, inner sep=1pt},
        scale=2
    ]

    \node (C) at (0,0) {$1$};

    \node (1) at (90:1.4)  {$2$};
    \node (2) at (18:1.4)  {$3$};
    \node (3) at (-54:1.4) {$4$};

    \draw[thick] (C) -- node[lbl, left=2pt]       {$a$} (1);

    \draw[thick, blue] (1) -- node[lbl, left=-2pt] {$b_1$} (2);

    \draw[thick, red, dashed] (1) -- node[lbl, above left=2pt] {$b_2$} (3);

    \end{tikzpicture}
    \caption{Node $2$ is connected to node $1$ with weight $a$ and 
    to satellite nodes $3$, and $4$ with weights $b_1$, and $b_2$ respectively.}
    \label{fig:6qudit_graph_state_gens}
\end{figure}
\begin{figure}[h]
    \centering
    \begin{tikzpicture}[
        every node/.style={circle, draw=black, fill=white, minimum size=4mm, font=\large},
        lbl/.style={draw=none, fill=none, font=\small, inner sep=2pt},
        dot/.style={draw=none, fill=none, font=\Large, inner sep=1pt},
        scale=1
    ]

    \node (2) at (0,3) {$2$};

    \node (1) at (0,0) {$1$};
    \draw[thick] (1) -- node[lbl, left=2pt] {$a$} (2);

    \node (3)   at (1.2,  2.632)  {$3$};
    \node (4)   at (2.25, 1.984)  {$4$};
    \node (5)   at (2.9,  0.768)  {$5$};
    \node (m1)  at (1.077,-2.8)   {$m{+}1$};

    \draw[thick] (2) -- node[lbl, above=2pt]  {$b_1$}     (3);
    \draw[thick] (2) -- node[lbl, right=20pt] {$b_2$}     (4);
    \draw[thick] (2) -- node[lbl, left=2pt]   {$b_3$}     (5);
    \draw[thick] (2) -- node[lbl, right=2pt]  {$b_{m-1}$} (m1);

    \filldraw[black] (1.556, 1.444) circle (0.5pt); 
    \filldraw[black] (1.384, 1.290) circle (0.5pt); 
    \filldraw[black] (1.198, 1.155) circle (0.5pt); 
    \filldraw[black] (0.999, 1.040) circle (0.5pt); 
    \filldraw[black] (0.788, 0.946) circle (0.5pt); 
    \end{tikzpicture}
    \caption{Node $2$ is connected to node $1$ with weight $a$ and 
    to satellite nodes $3, 4, 5, \ldots, m+1$ with weights $b_1, b_2, b_3, \ldots, b_{m-1}$, respectively.}
    \label{fig:star_graph}
\end{figure}
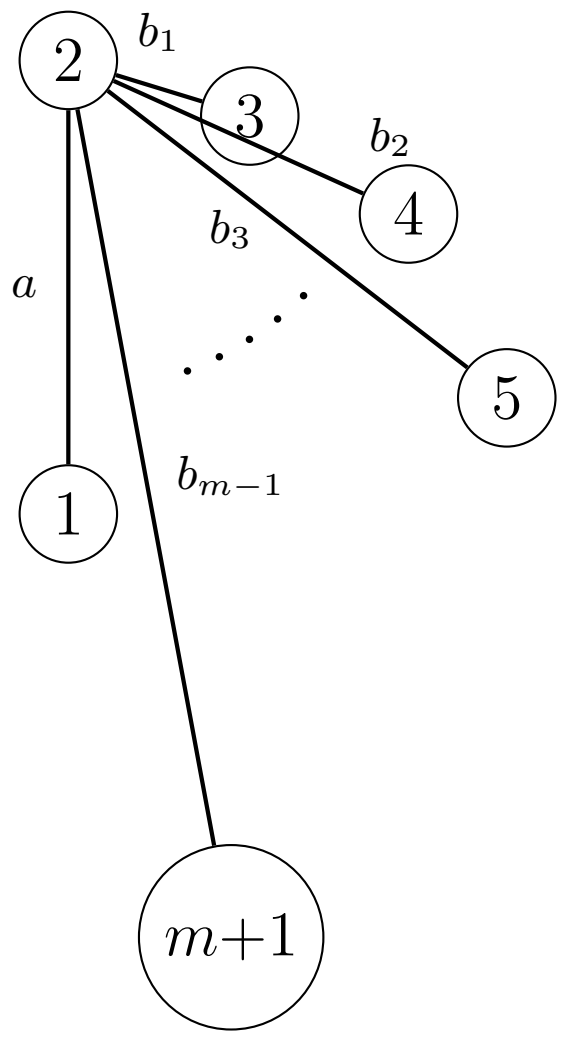

In Fig. \ref{fig:6qudit_graph_state}, we can see that if we know the connection of node 2 with nodes 1, 3, and 4, we can prepare the rest of the graph. The weight of the edge between node 1 and any other node $i$ equals the weight of the edge between nodes 1 and 2, namely $a$. Similarly, the weight $b_1$ of the edge between nodes 2 and 3 determines the weight of all nearest-neighbour edges among the satellite nodes, and the weight $b_2$ of the edge between nodes 2 and 4 determines the weight of all next-nearest-neighbour edges among the satellite nodes. This is illustrated in Fig. \ref{fig:6qudit_graph_state_gens}. 
Similarly for a $2m$-qudit graph state, it suffices to know the weights from node 2 to nodes 1,3,...,$m+1$ as illustrated in  Fig. \ref{fig:star_graph}. The weight of the edge between node 1 and any other node equals the weight of the edge between nodes 1 and 2. For $j>m+1$, the weight of the edge between node 2 and $j$, equals the weight of the connection between nodes 2 and $2m+3-j$. The weight of connection  between any two satellite nodes $i$ and $j$, where $i\neq 2$, $j\neq 2$, and $j>i$, is the same as the weight of the connection  between nodes 2 and $j-i+2$.
Thus, knowing the value of $a$, and the generating vector 
\begin{equation}
    R = (b_1,\ b_2,\ \ldots,\ b_{m-1}) \in \mathds{Z}_p^{m-1}.
\end{equation}
together uniquely determines the graph state. The above examples are for when the number of qudits are even, i.e, $2m$. A similar structure can be observed in the graph and the adjacency matrix when the number of qudits are odd, i.e, $2m+1$. The only difference will be that in the second row of the adjacency matrix, the term $b_m$ won't have a mirror image, and there will be $m+1$ free parameters. \par
Before proving Theorem \ref{theorem:1} note that
    if \begin{equation}
        \left(\begin{array}{c|c}
         \mathbf{X} & \mathbf{Z}\\
         
    \end{array}\right)
    \end{equation}
    is the check matrix of an $n$-qudit stabilizer state where $\mathbf{X}\text{, }\mathbf{Z}\in Z_p^{n\times n}$
    then, by elementary row operations, this can be brought to the form
\begin{equation}
    \left(
    \begin{array}{cccccc|cccccc}
        1&&&\overline{X}_x&&&0&&&\overline{X}_z&&\\
        0&&&\overline{Z^{-1}}_x&&&1&&&\overline{Z^{-1}}_z&&\\
        0&&&&&&0\\
        \vdots&&&C_x&&&\vdots&&&C_z\\
        0&&&&&&0
    \end{array}
    \right)
    \label{eq:mat}
\end{equation}
Here $(C_x|C_z)$ is the check matrix of the code subspace and $C_x$, $C_z\in \mathds{Z}_p^{n-2\times n-1}$. $(\overline{X}_x|\overline{X}_z)$ and $(\overline{Z}^{-1}_x|\overline{Z}^{-1}_z)$ represent the logical Pauli $\overline{X}$ and $\overline{Z}^{-1}$ operators respectively. Before starting the main proof, we first state a simple result, which follows directly from the definition of logical operators \cite{1999} being elements of the quotient set $C_{P_n}(S)/S$ . This will then be used in the proof of Theorem \ref{theorem:1}.
\begin{theorem}
\label{theorem:cor}
    Let $S$ be the stabilizer group of the code subspace. Let
$\overline{X}_1$ and $\overline{X}_2$ be two logical Pauli $X$ operators (acting on the same logical qudit). Then there exists $t \in S$ such that
\[
\overline{X}_1 = \overline{X}_2 t.
\]
\end{theorem}
\begin{proof}
    \begin{equation*}
\begin{aligned}
\overline{X}_1 \lvert \overline{k} \rangle &= \lvert \overline{k+1} \rangle \quad \forall k \in \mathds{Z}_p\\
\overline{X}_2 \lvert \overline{k} \rangle &= \lvert \overline{k+1} \rangle \quad \forall k \in \mathds{Z}_p
\end{aligned}
\end{equation*}

Since $\overline{X}_1$ and $\overline{X}_2$ are both Pauli operators, there must be a Pauli string $t$ with a coefficient which is a power of $\omega$ such that
$\overline{X}_1 = \overline{X}_2 t$.

\begin{align*}
\implies &\overline{X}_2 t \lvert \overline{k} \rangle = \lvert \overline{k+1} \rangle,\\
&\overline{X}_2 \lvert \overline{k} \rangle = \lvert \overline{k+1} \rangle.\\
\implies &t \lvert \overline{k} \rangle = \overline{X}_2^{-1} \lvert \overline{k+1} \rangle,\\
&\lvert \overline{k} \rangle = \overline{X}_2^{-1} \lvert \overline{k+1} \rangle.\\
\implies &t\lvert \overline{k} \rangle =\lvert \overline{k} \rangle \quad \forall k \in \mathds{Z}_p,
\end{align*}

which implies $t \in S$.
\end{proof}

Now we proceed to prove Theorem \ref{theorem:1}.
\begin{proof}From the definition of graph states, 

$$
|G\rangle=\prod_{i 	<j} CZ_{i j}^{A_{i, j}}|\tilde{0}\rangle^{\otimes n}
$$

where 

$$
\begin{aligned}
& |\widetilde{0}\rangle=\frac{1}{\sqrt{p}}(|0\rangle+|1\rangle+\cdots+|p-1\rangle) \\
& \mathrm{CZ}_{ij}=\sum_{k=0}^{p-1}|k\rangle\langle k|_i \otimes Z_j^k=\sum_{k, l=0}^{p-1} \omega^{k l} | k\rangle\langle k|_i \otimes | l\rangle\langle l|_j
\end{aligned}
$$
By expanding the first qudit, we can rewrite $|G\rangle$ as 
\begin{equation}
\label{eq:12}
    \begin{aligned}
|G\rangle=&|0\rangle\left(\prod_{\substack{i 	< j  \\ i
>1}}CZ_{ij}^{A_{i,j}}|\tilde{0}\rangle^{\otimes n-1}\right)\\+&|1\rangle\left(\prod_{j=2}^nZ_j^{1.A_{1,j}}\right)\left(\prod_{\substack{i 	< j  \\ i
>1}}CZ_{ij}^{A_{i,j}}|\tilde{0}\rangle^{\otimes n-1}\right)\\+&|2\rangle\left(\prod_{j=2}^nZ_j^{2.A_{1,j}}\right)\left(\prod_{\substack{i 	< j  \\ i
>1}}CZ_{ij}^{A_{i,j}}|\tilde{0}\rangle^{\otimes n-1}\right)\\+\cdots+&|p-1\rangle\left(\prod_{j=2}^nZ_j^{\left(p-1\right).A_{1,j}}\right)\left(\prod_{\substack{i 	< j  \\ i
>1}}CZ_{ij}^{A_{i,j}}|\tilde{0}\rangle^{\otimes n-1}\right)
\end{aligned}
\end{equation}
Comparing with equation \ref{eq:2} we identify,
\begin{equation}
    \begin{aligned}
        |\overline{0}\rangle&=\prod_{\substack{i< j  \\ i >1}}CZ_{ij}^{A_{ij}}|\tilde{0}\rangle^{\otimes n-1}\\|\overline{k}\rangle&=\prod_{j=2}^nZ_j^{1.A_{1,j}}|\overline{k-1}\rangle
    \end{aligned}
    \label{eq:13}
\end{equation}
Now suppose $A_{1,2}=A_{1,3}=\cdots= A_{1,n}$ and $
A_{i, j}=A_{i+1, j+1}\text{ such that } i\text{, }j\in \{2,3,...,n\}\text{ with indices taken modulo $n$ (i.e., }n+1=2\text{)}.   
$ Let C be the cyclic permutation operator. 
\begin{equation}
\label{eq:14}
    \begin{aligned}
        C|\overline{0}\rangle&=C\Big[\prod_{\substack{i< j  \\ i >1}}CZ_{ij}^{A_{ij}}\Big]C^\dagger C|\tilde{0}\rangle^{\otimes n-1}\\&=C\Big[\prod_{\substack{i< j  \\ i >1}}CZ_{ij}^{A_{ij}}\Big]C^\dagger |\tilde{0}\rangle^{\otimes n-1}\\
         &=\Big[\prod_{\substack{i< j  \\ i >1}}CZ_{i+1,j+1}^{A_{ij}}\Big]|\tilde{0}\rangle^{\otimes n-1}\\
         &=\Big[\prod_{\substack{i< j  \\ i >1}}CZ_{i+1,j+1}^{A_{i+1,j+1}}\Big]|\tilde{0}\rangle^{\otimes n-1}\\
&=\Big[\prod_{\substack{i< j  \\ i >1}}CZ_{i,j}^{A_{i,j}}\Big]|\tilde{0}\rangle^{\otimes n-1}\\
&=|\overline{0}\rangle
    \end{aligned}
\end{equation}
For the fifth equality we use the fact the adjacency matrix is symmetric and hence, $A_{i+1,2}=A_{2,i+1}$, and control-phase is invariant under SWAP, i.e, $CZ_{i,j}=CZ_{j,i}$. Now assume $|k\rangle$ is cyclic. We will show $|k+1\rangle$ is also cyclic.
From equation \ref{eq:13},$|\overline{k+1}\rangle=\prod_{j=2}^nZ_j^{1.A_{1,j}}|\overline{k}\rangle$
\begin{equation}
    \begin{aligned}
    \label{eq:15}
        C|\overline{k+1}\rangle&=C\Big[\prod_{j=2}^nZ_j^{1.A_{1,j}}\Big]C^\dagger C|\overline{k}\rangle\\
        &=C\Big[\prod_{j=2}^nZ_j^{1.A_{1,j}}\Big] C^\dagger|\overline{k}\rangle\\
        &=\prod_{j=2}^nZ_{j+1}^{1.A_{1,j}}|\overline{k}\rangle\\
        &=\prod_{j=2}^nZ_{j+1}^{1.A_{1,j+1}}|\overline{k}\rangle\\
        &=\prod_{j=2}^nZ_{j}^{1.A_{1,j}}|\overline{k}\rangle\\
        &=|\overline{k+1}\rangle
    \end{aligned}
\end{equation}
Hence we have proven one direction of the theorem. We now prove the converse.\\
Suppose $\{|\overline{0}\rangle,...,|\overline{p-1}\rangle\}$ are invariant under cyclic permutation.
\begin{equation}
\begin{aligned}
\label{eq:16}
C \lvert \overline{0} \rangle &= \lvert \overline{0} \rangle \\
\implies \prod_{\substack{i< j  \\ i >1}} CZ_{i+1,\,j+1}^{A_{i,j}} \lvert \tilde{0} \rangle^{\otimes (n-1)}
&= \prod_{\substack{i< j  \\ i >1}} CZ_{i,j}^{A_{i,j}} \lvert \tilde{0} \rangle^{\otimes (n-1)}\\
\implies \prod_{\substack{i< j  \\ i >1}} CZ_{i+1,\,j+1}^{A_{i,j}} \lvert \tilde{0} \rangle^{\otimes (n-1)}
&= \prod_{\substack{i< j  \\ i >1}} CZ_{i+1, j+1}^{A_{i+1,j+1}} \lvert \tilde{0} \rangle^{\otimes (n-1)}
\end{aligned}
\end{equation}

Note that both the LHS and RHS are graph states which are exactly equal. Since there is a one-to-one correspondence between a graph state and its adjacency matrix, we get

\begin{equation}
\begin{aligned}
    \label{eq:17}
A_{i+1,\,j+1} = A_{i,j}, &\text{ for }i\text{, }j\in \{2,3,\ldots,n\}\text{ and indices }\\ &\text{ taken modulo $n$}.
\end{aligned}
\end{equation}
To prove the remaining condition,
\[
C \,|\overline k\rangle \;=\; |\,\overline{k}\,\rangle 
\quad\quad 
\text{where } k \in \mathds{Z}_p
\]\[
\Rightarrow \; 
C \Big( \prod_{j=2}^{n} Z_j^{A_{1,j}} \Big) C^\dagger C |\,\overline{k-1}\,\rangle
\;=\;
\prod_{j=2}^{n} Z_j^{A_{1,j}} \; |\,\overline{k-1}\,\rangle
\]

\[
\implies \Big( \prod_{j=2}^{n} Z_{j+1}^{A_{1,j}} \Big) \, |\overline{k-1}\rangle
\;=\;
\prod_{j=2}^{n} Z_j^{A_{1,j}} \, |\,\overline{k-1}\rangle
\quad\quad
\]

\begin{equation}
\label{eq:18}
    \implies \prod_{j=2}^{n} Z_j^{A_{1,\,j-1}} \, |\,\overline{k-1}\rangle
\;=\;
\prod_{j=2}^{n} Z_j^{A_{1,j}} \, |\overline{k-1}\rangle
\end{equation}
Here $|\overline{0-1}\rangle=|\overline{p-1}\rangle$ and $A_{1,2-1}=A_{1,n}$.\\
The check matrix of a graph state looks like\bigskip
\[
\begin{bmatrix}
1 & 0^{1\times n-1} & \;\; \Bigg| \;\; & 0 & \;\; \overline{X_z} \;\; & \\
0^{n-1 \times 1} & \mathds{I}^{n-1\times n-1 } & \;\; \Bigg| \;\; & \overline{X_z}^T & \tilde{A} & \\
\end{bmatrix}
\]
where $\tilde{A}$ is a symmetric $(n-1)\times (n-1)$ matrix.

\noindent
We observe  that
\[
\prod_{j=2}^n Z_j^{A_{1,j}}
\]
is actually a logical Pauli $\overline{X}$ operator. This can also be seen from Eq. (\ref{eq:13}). We denote this operator $\overline{X}_1$.

Hence from Eq. (\ref{eq:18}),
\[
\prod_{j=2}^n Z_j^{A_{1,\,j-1}}
\]
is also a logical Pauli $\overline{X}$ operator. We will denote this operator $\overline{X}_2$.

From Theorem \ref{theorem:cor}, there exists an element 
\[
s \in \mathcal{S} \quad \text{such that} \quad \overline{X}_2 = \overline{X}_1 s.
\]
where $S$ is the stabilizer subgroup of the code subspace.
To find the group $\mathcal{S}$ we need to bring the given check matrix to the structure described in Eq. (\ref{eq:mat}) via elementary row operations. Now note that the row rank of the $(n-1)\times (n-1)$ identity block in the X part of the check matrix is $n-1$. Hence after the elementary row operations this rank is preserved; consequently the last $n-2$ rows will also be linearly independent. Therefore all nontrivial elements of S will contain at least one Pauli X factor. But neither $\overline{X}_1$ nor $\overline{X}_2$  have any Pauli X factor. 
\begin{equation}
    \begin{aligned}
    \label{eq:19}
        \implies& s=\omega^k\mathds{I}\\
        &\text{But this is possible only when $\omega^k$=1}\\
        \implies& \overline{X}_1=\overline{X}_2  \\      \implies& \prod_{j=2}^n Z_j^{A_{1,j}}=\prod_{j=2}^n Z_j^{A_{1,j-1}}\\
        \implies& A_{1,j}=A_{1,j-1} 
    \end{aligned}
\end{equation}

Hence they have to be exactly the same.
$$\implies A_{1,j}=A_{1,j+1}\quad \forall j\in\{2,..,n\}$$
This completes the proof.
\end{proof}
    \section{Possible Holographic codes}
    \label{subsec:Phc}
Using the conditions established in Sections~\ref{subsec:Ags} and~\ref{subsec:Cecc}, we identify the states that satisfy both conditions. For $2m$-qudit graph states with each qudit of prime dimension $p$, we choose the graph states with adjacency matrix which follow Theorem \ref{theorem:1} and the graph states which are not AME are filtered out using Theorem \ref{theorem:AMEgraphog}. We found that for $2m$ = 4, 8, 10, 12, there exists a bipartition such that the corresponding submatrix as defined in Theorem \ref{theorem:AMEgraphog}, that is never full row rank over $\mathds{Z}_p$ for any prime $p$. The bipartitions $(B,C)$ are as follows: 
 \begin{equation}
     \begin{aligned}
     \label{eq:parts}
         2m&=4\quad B=\{1,2\}\quad C=\{3,4\}\\
         2m&=8\quad B=\{1,2,3,4\}\quad C=\{5,6,7,8\}\\
         2m&=10\quad B=\{1,2,3,5,8\}\quad C=\{4,6,7,9,10\}\\
         2m&=12\quad B=\{1,2,3,4,5,6\}\quad C=\{7,8,9,10,11,12\}\\
     \end{aligned}
 \end{equation}
 For $2m$ = 6, both conditions are satisfied for any prime $p$ provided $a\neq0, b_1\neq b_2$ in the adjacency matrix given in Eq.~(\ref{eq:6qudit}). These statements are derived in the Appendix \ref{sec:a1} and \ref{sec:a2}. For bigger values of $m$, we ran a Python code. For a $2m$-qudit graph state where each qudit is of prime dimension $p$, the adjacency matrix is determined by $m$ free parameters $a\in \{1,2,..,p-1\}$ and $b_1$,...,$b_{m-1}\in \mathds{Z}_p$. Hence an exhaustive search for the AME condition will require checking $p^{m-1}(p-1)$ graph states. However, the search space can be substantially reduced using the following three observations.
 \begin{enumerate}
     \item The adjacency matrix of the graph state is symmetric, and $|B|=|C|=m$. Hence, the submatrix corresponding to the bipartition $(C,B)$, i.e., selecting columns from the set $B$, and rows from the set $C$, is transpose of the submatrix corresponding the bipartition $(B,C)$. Both bipartitions yield the same rank, and it suffices to check only one of each complementary pair. This can be achieved by ensuring $1\in B$, so that the  first row of every submatrix examined takes the form
\[ (
a \quad a \quad \overset{\text{m}}{\cdots}\quad a
)  \in Z_p^ m
\]
   \item It suffices to verify the AME condition only for adjacency matrices with $a=1$. To see this suppose $a\neq 1$ and $a\neq 0$. Since $p$ is prime and $a \neq 0$, the inverse $(a)^{-1}$ exists in $\mathds{Z}_p$. Multiplying the first row of any submatrix $M_{BC}$ by $(a)^{-1}$ is an elementary row operation, which does not affect the row rank. Therefore, the submatrix $M_{BC}$ corresponding to $a\neq 1$ has full row rank if and only if the submatrix corresponding to $a = 1$ has full row rank. It follows that a graph state with $a = 1$ is AME if and only if the graph state with the same values of $b_1, \ldots, b_{m-1}$ and any nonzero $a\neq 1$ is also AME. This reduces the $a$-dimension of the search from $p-1$ values to a single case.
   
    \item For a $2m\times 2m$ adjacency matrix A, given $a$, it is completely characterized by the generating vector
\begin{equation}
    R = (b_1,\ b_2,\ \ldots,\ b_{m-1}) \in \mathds{Z}_p^{m-1}.
\end{equation}
For a given vector $R$, let $k \in \{0, 1, \ldots, m-2\}$ be the smallest index such that $b_1 = \cdots = b_k = 0$ and $b_{k+1} \neq 0$ , i.e., the number of leading zeros in $R$. Consider two generating vectors that share the same leading-zero structure:
\begin{equation}
\begin{aligned}
     &R = (0,\ldots, 0,\ b_{k+1},\ b_{k+2},\ \ldots,\ b_{m-1}), \\ &R' = (0, \ldots, 0,\ 1,\ b_{k+1}^{-1}b_{k+2},\ \ldots,\ b_{k+1}^{-1}b_{m-1}),
\end{aligned}
\end{equation}
so that $R = b_{k+1} \cdot R'$ in $\mathds{Z}_p^{m-1}$. Every entry from rows $2$ through $m$ of any submatrix $M_{BC}$ that we consider is one of the $b_i$ values. Hence rows 2 to $m$ of a submatrix $M_{BC}$ derived from any bipartition $(B,C)$, such that $1\in B$ and the adjacency matrix constructed from $R$, are exactly $b_{k+1}$ times rows 2 to $m$ of the submatrix $M'$ derived from the same bipartition and adjacency matrix constructed from $R'$. Multiplying each of the rows 2 to $m$ of $M_{BC}$ by $b_{k+1}^{-1}$ is a sequence of elementary row operations, which preserves row rank. Hence $M_{BC}$ has full row rank if and only if $M'$ has full row rank. It therefore suffices, for each value of $k \in \{0, 1, \ldots, m-2\}$, to consider only generating vectors with $b_1 = \cdots = b_k = 0$, $b_{k+1} = 1$, and $b_{k+2}, \ldots, b_{m-1} \in \mathds{Z}_p$ arbitrary. If for one of these cases an AME state is found then the graph state with adjacency matrix whose generating vector is a multiple of the original generating vector is also an AME. Furthermore, given $R$, $R'$ is the unique vector with $k$ leading $0's$, and  $b_{k+1}=1$ which is a factor of $R$ in $\mathds{Z}_p$. For a given $k$, we can thus find all the unique AME states by simply multiplying an AME generating vector with all elements from $\{1,2,\cdots,p-1\}$.

 \end{enumerate}

Using these observations we have run a Python program for some $2m\geq14$, and the number of graph states satisfying both conditions for some $m$, and $p$ is given in the Table~\ref{tab:holographic_states}. The Python code and the possible adjacency matrices of graph states are available (See section \ref{sec:data}). Since we have used the above observations, for a given $m$, and $p$, for a given adjacency matrix, we can generate $(p-1)^2$ more adjacency matrices; first by replacing $a=1$ with any $a\in\{1,2,\cdots,p-1\}$ and then multiplying the generating rows of the adjacency matrix with an element from $\{1,2,\cdots,p-1\}$. This will then give the exhaustive set of adjacency matrices which are AME and follow Theorem \ref{theorem:1}.
 \begin{table}[h]
 \centering
 \renewcommand{\arraystretch}{1.3}
 \begin{tabular}{c|ccccccccccccccc}
 \hline\hline
 \multirow{2}{*}{$p$} & \multicolumn{9}{c}{$2m$} \\
 \cline{2-16}
  & &4 & 6&8 & 10 & 12 & 14 & 16 & 18 & 20 & 22 & 24 & 26 & 28 &30\\
 \hline
 2  && 0 &2& 0 & 0 & 0 & 0      & 0 & 0  & 0 & 0 & 0 & 0 &0&0\\
 3  && 0 &12& 0 & 0 & 0 & 0      & 0 & 0  & 0 & 0 & 0 & 0 &0&0\\
 5  && 0 &80& 0 & 0 & 0 & 80     & 0 & 80 & 0 & 0 & 0 & 0 &\multicolumn{2}{c}{---} \\
 7  && 0 &252& 0 & 0 & 0 & 252    & 0 & 252& 0 & \multicolumn{5}{c}{---} \\
 11 && 0 &1100& 0 & 0 & 0 & 159500 & 0 & 1100& \multicolumn{6}{c}{---} \\
 \hline\hline
 \end{tabular}
 \caption{Number of $[[2m,0]]_p$ graph states satisfying both the AME condition 
 (Theorem~\ref{theorem:AMEgraphog}) and the cyclic permutation invariance condition (Theorem~\ref{theorem:1}), 
 for various values of the qudit number $2m$ and qudit dimension $p$. 
 A dash (---) indicates that the computation was not carried out because the search space was too large. No AME states are found for $p=2$ and 2m$\geq$8, which is consistent with the known result that no qubit AME states exist for more than six qubits \cite{Huber_2017, Scott_2004}}
 \label{tab:holographic_states}
 \end{table}
We notice an interesting pattern in the admissible graph states. For $2m=14$ and $p=5$ and $7$, the elements of the generating vector satisfy $b_1=b_3=b_4\neq b_2=b_5=b_6$. For $p=11$ not all generating vectors satisfy this property, however the matrices constructed from generating vectors that satisfy this property are admissible. For $2m=18$ and $p=5$, $7$, and $11$, the elements of the generating vector satisfy $b_1=b_2=b_4=b_8\neq b_3=b_5=b_6=b_7$. It is possible that for higher values of $p$, there are states whose generating vectors do not satisfy this pattern.

\section{Constructing Holographic Error-Correcting Codes}
\label{sec:chec}
 \begin{figure*}[!t]
     \centering
     \begin{subfigure}[t]{0.24\textwidth}
\includegraphics[width=\linewidth,height=0.25\textheight,keepaspectratio]{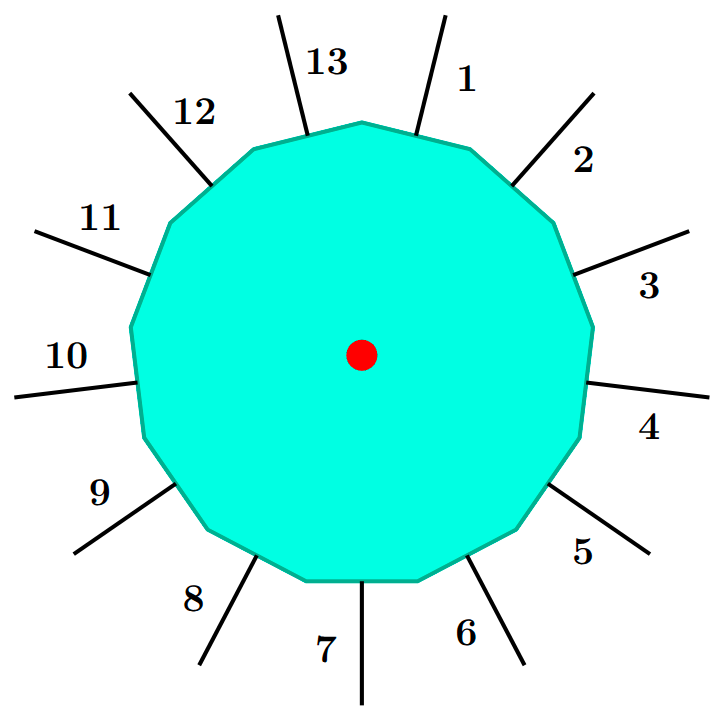}
         \caption{The tensor representation of the $[[13,1]]$ code ($2m=14$). The bulk leg, shown as the red dot, is the logical input qudit. The 13-sided polygon represents the encoding isometry, and the 13 legs on its sides represent the 13 physical qudits into which the logical qudit is encoded.}
         \label{fig:13gon}
     \end{subfigure}
     \hfill
     \begin{subfigure}[t]{0.24\textwidth}
\includegraphics[width=\linewidth,height=0.25\textheight,keepaspectratio]{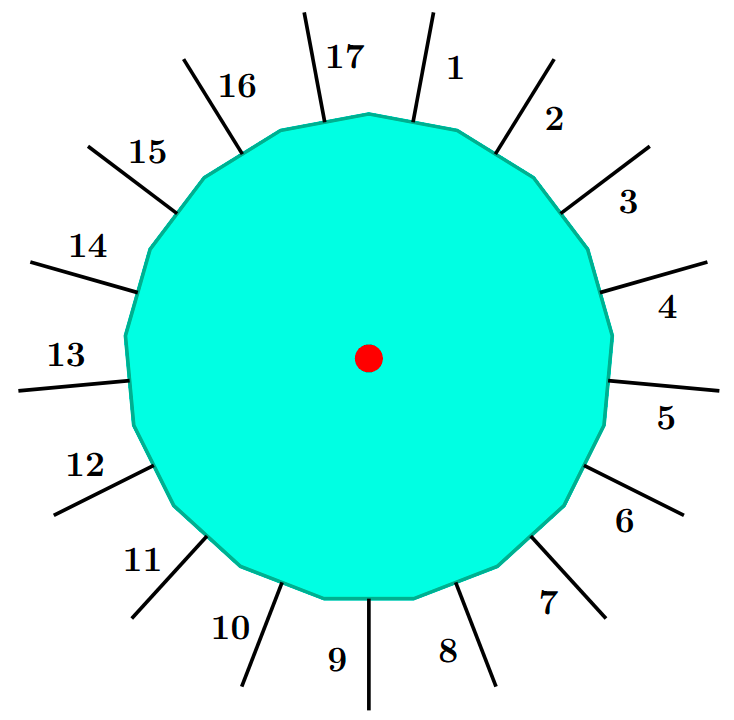}   
        \caption{The tensor representation of the $[[17,1]]$ code ($2m=18$). The bulk leg, shown as the red dot, is the logical input qudit. The 17-sided polygon represents the encoding isometry, and the 17 legs on its sides represent the 17 physical qudits into which the logical qudit is encoded.}
        \label{fig:17gon}
     \end{subfigure}
     \begin{subfigure}[t]{0.24\textwidth}
\includegraphics[width=\linewidth,height=0.25\textheight,keepaspectratio]{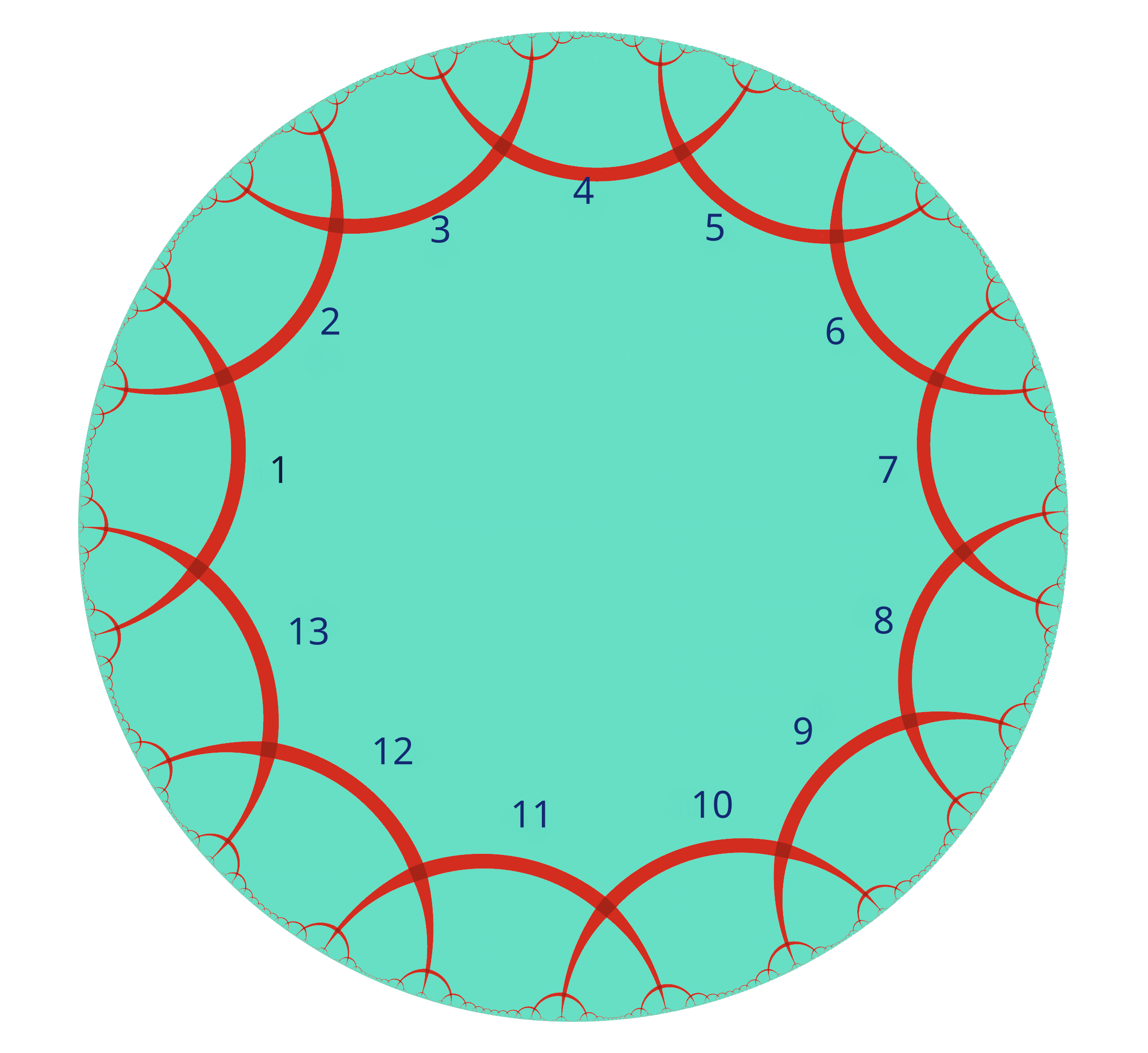}
         \caption{\{13,4\} tiling of the negatively curved space. The tensor from Fig. \ref{fig:13gon} is used to construct a tensor network  dual to this tiling.}
         \label{fig:13code}
     \end{subfigure}
     \begin{subfigure}[t]{0.24\textwidth}
         \includegraphics[width=\linewidth,height=0.25\textheight,keepaspectratio]{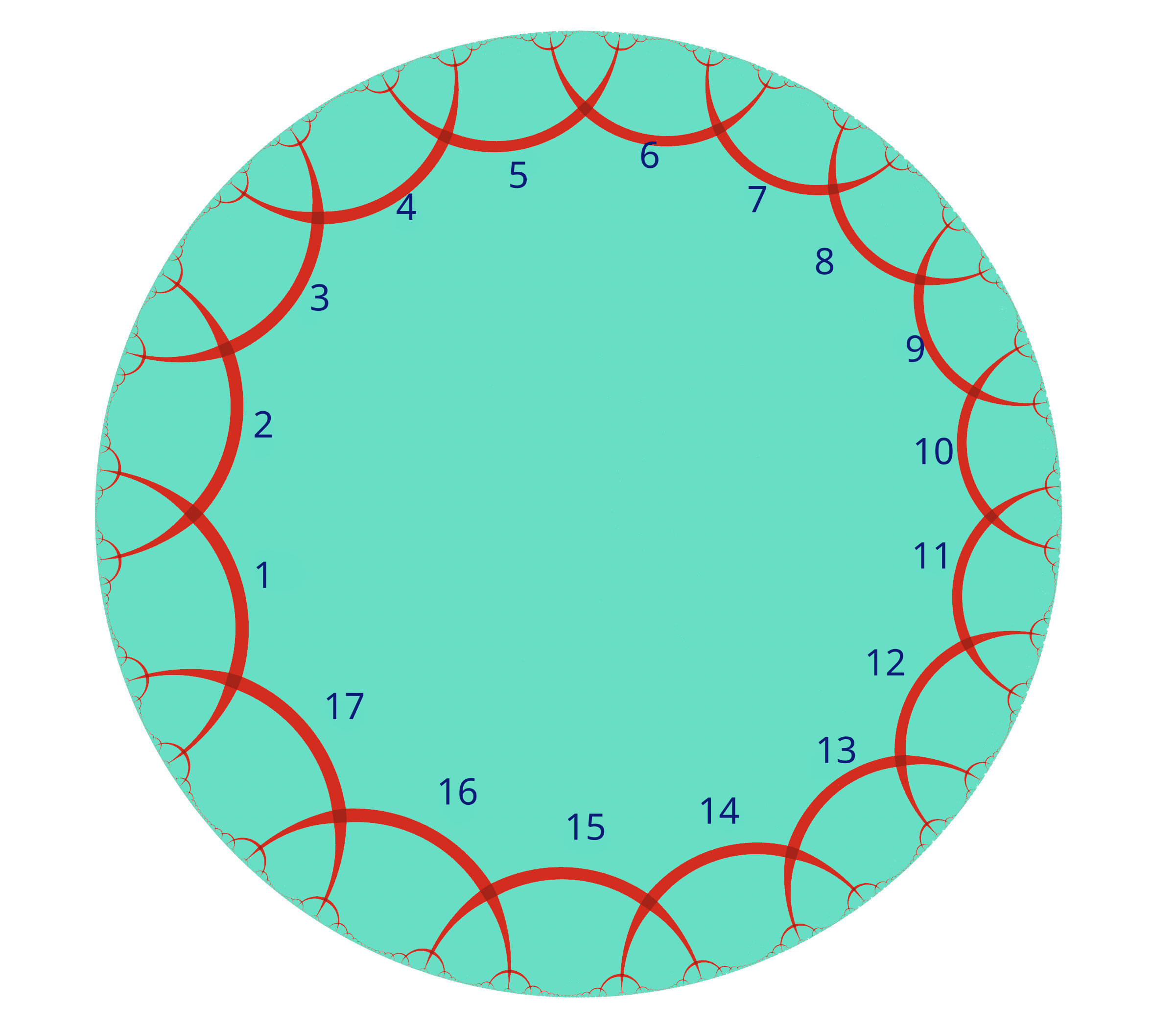}
         \caption{\{17,4\} tiling of the negatively curved space. The tensor from Fig. \ref{fig:17gon} is used to construct a tensor network dual to this tiling.}
         \label{fig:17code}
     \end{subfigure}
     \caption{Individual tensors and the underlying tiling of the 13-sided code and the 17-sided code.}
   \end{figure*}

We now construct two tensor networks which are holographic codes, using tensors with $2m=14$ and $2m=18$ legs respectively. As can be seen in Table (\ref{tab:holographic_states}) for local prime dimension $11\geq p\geq5$, such tensors, or equivalently quantum states, exist. Each tensor in the tensor network has $2m$ legs. Here, a $2m$-legged tensor is interpreted as a $[[2m-1,1]]$ code. It is represented as a $2m-1$ sided regular polygon with legs coming out of each of its edges which denote the physical qudits and one leg coming out from the center which denotes the logical qudit. See Fig. \ref{fig:pentagon} for the case of $2m=6$ and Fig. \ref{fig:13gon} and Fig. \ref{fig:17gon}
for $2m=14$ and $2m=18$ case respectively. The tensor network is constructed by contracting the boundary legs of several such tensors in such a manner that it is dual to a tiling of the negatively curved space. This tensor network is itself an error correcting code encoding the bulk legs (logical qudits) into the boundary legs (physical qudits).
Superimposing the tensor network on top of the tiling gives the full description of the space. The regular tiling of a space is represented using $\{r,q\}$, where $r$ is the number of sides of the regular polygon and $q$ is the number of polygons meeting at a vertex. A regular tiling $\{r,q\}$ covers a negatively curved space if and only if $\frac{1}{r}+\frac{1}{q}<\frac{1}{2}$ \cite{maurice2009newsplittingalgorithmicstudy,keller2011curvature}. 
The tiling in the HaPPY code (built from tensors with $2m=6$ legs) is a $\{5,4\}$ tiling \cite{Pastawski_2015}. For the holographic codes constructed using $2m=14$ and $2m=18$ tensors, we choose the underlying tilings to be $\{13,4\}$ and $\{17,4\}$ respectively (See Fig. \ref{fig:13code} and Fig. \ref{fig:17code}). We define the 13-sided family of holographic codes as the set of all tensor networks dual to the $\{13,4\}$ tiling whose tensors are 14 qudit graph states, interpreted as a $[[13,1]]$ code, of any prime local dimension satisfying Theorems~\ref{theorem:AMEgraphog} and {\ref{theorem:1}}. Similarly, we define the 17-sided family of holographic codes as the set of all tensor networks dual to $\{17, 4\}$ tiling whose tensors are 18 qudit graph states, interpreted as a $[[17,1]]$ code, of local prime dimension $p$ satisfying Theorems~\ref{theorem:AMEgraphog} and {\ref{theorem:1}}. We then study and compare some of their holographic properties with those of the holographic code built using $2m=6$ tensors on the same tiling as the HaPPY code, i.e., $\{5,4\}$. The properties we study are independent of the local qudit dimension and of the individual tensor used to build the network within each family and depend only on the geometry of the underlying tiling and the number of legs in a tensor. Hence these properties of the holographic code built using $2m=6$ tensor, irrespective of the dimension of the qudits and the state of the individual tensor (as long as it is AME), are the same as those of the HaPPY code and have been studied in detail in \cite{Pastawski_2015}. For the same reason, we treat each family as a single tensor network, which we call the 13-sided code and the 17-sided code respectively, irrespective of the local dimension. The properties we derive for the 13-sided code and 17-sided code apply to all holographic codes in the 13-sided family and 17-sided family respectively, irrespective of the local dimension.   \par
 
Given a holographic code, let $\mathcal{N}_{\text{bulk}}$ denote the number of bulk legs (logical qudits) and $\mathcal{N}_{\text{boundary}}$ denote the number of boundary legs (physical qudits). The rate of a code is defined as the ratio of logical qudits to physical qudits, i.e, $\frac{\mathcal{N}_{\text{bulk}}}{\mathcal{N}_{\text{boundary}}}$. We show in Appendix \ref{sec:a3} that for the tensor network built using 13-sided polygons, the rate of the code at the asymptotic limit approaches
\begin{equation}
    R_{13}= \frac{\mathcal{N}_{\text{bulk}}}{\mathcal{N}_{\text{boundary}}} \rightarrow 0.09245
\end{equation}
For the tensor network built from 17-sided polygons, the rate at asymptotic limit approaches
\begin{equation}
    R_{17}= \frac{\mathcal{N}_{\text{bulk}}}{\mathcal{N}_{\text{boundary}}} \rightarrow 0.0672673
\end{equation}
It is shown in \cite{Pastawski_2015}, that for the tensor network built from pentagons, the rate of the code approaches
\begin{equation}
    R_{5}= \frac{\mathcal{N}_{\text{bulk}}}{\mathcal{N}_{\text{boundary}}} \rightarrow 0.447
\end{equation}
Heuristically, a lower rate generally ensures better protection against errors, since each logical qudit is encoded in more physical qudits. This becomes more apparent in Section~\ref{sec:ET} where the erasure thresholds for the three cases is discussed. \\
\section{Operator Pushing and Reconstruction of bulk operator}
\label{subsec:Rbo}
\begin{figure}[hbt]
\centering
\includegraphics[width=\linewidth]{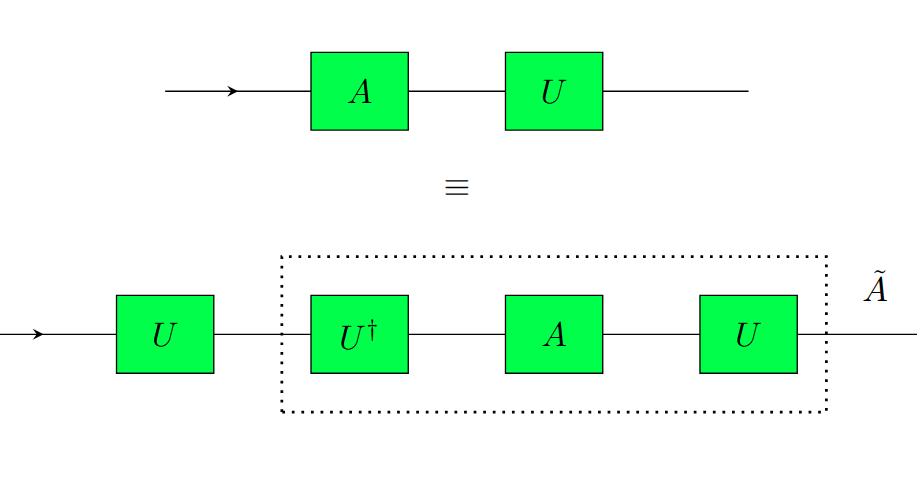}
\caption{The operator $A$ is pushed from the input of the isometric tensor to the output, and it becomes the operator $\tilde{A}=UAU^{\dagger}$, as described in \cite{Pastawski_2015}.}
\label{fig:oppush}
\end{figure}

Before comparing a few other properties of the tensor networks, we briefly discuss the procedure for reconstructing a bulk operator, which is detailed in \cite{Pastawski_2015}. Essential to this is the operator pushing property of isometries.
An isometry $U$ is a map from a Hilbert space $\mathcal{H_A}$ to a Hilbert space $\mathcal{H_B}$ that preserves the inner product. This implies that $dim(\mathcal{H_A})\leq dim(\mathcal{H_B})$.
We denote $U$ as a tensor whose incoming legs represent the Hilbert space $\mathcal{H_A}$, and the outgoing legs represent the Hilbert space $\mathcal{H_B}$. The operator pushing criterion states that any operator $A$ acting on the incoming legs can be pushed through the tensor, resulting in an operator $\tilde{A}=U A U^\dag$ acting on the outgoing legs(See Fig.~\ref{fig:oppush}). This follows from the property of isometric tensors $U^{\dag}U=\mathds{I}_{\mathcal{H}_A}$. 
\begin{equation}
    UA=UAU^\dag U=\tilde{A}U
\end{equation}

 \par
 An $n$-leg tensor $U_{i_1,i_2,..,i_{n}}$ is a perfect tensor if it is an isometry for any choice of input and output legs, such that there are at most $\lfloor\frac{n}{2}\rfloor$ incoming legs. Here, the $n$-leg tensor $U_{i_1,i_2,..,i_{n}}$ can be interpreted as a quantum state having $n$ qudits. This state is given by:
\begin{equation}
    \label{eq:tensstate}
    \vert U\rangle=\sum_{i_1,i_2,...,i_{n}=0}^{p-1} U_{i_1,i_2,..,i_{n}} \vert i_1,i_2,...,i_{n} \rangle
\end{equation}
The procedure for interpreting this quantum state as a map with $1$ input leg and $n-1$ output legs is  described in Section~\ref{subsec:SsSc}. We can obtain an isometric map if the state $U$ is maximally entangled across the bipartition of the input and output qudits. A similar procedure can be used to interpret the state as a map from $k$ inputs to $(n-k)$ outputs. It is now clear that when an $n$-qudit state is maximally entangled across all bipartitions, i.e., when it is an AME state (See def. \ref{def:amegrph}), it corresponds to a perfect tensor. The converse statement also holds: if the map is an isometry from $k$ inputs to $n-k$ outputs, then it maps an orthonormal basis of the $k$-qudit Hilbert space to an orthonormal basis of the $(n-k)$-qudit Hilbert space. Consequently, the reduced density matrix on the k qudits of the state $\vert U \rangle$ constructed from the isometry is proportional to identity. On pushing $X$ and $Z$, from the logical input to the physical output, we get the Pauli strings of their logical operators $\overline{X}$ and $\overline{Z}$ acting on the physical qudits. \par
\begin{figure*}[!t]
     \centering
     \begin{subfigure}[t]{0.48\textwidth}
\includegraphics[width=\linewidth,height=0.25\textheight,keepaspectratio]{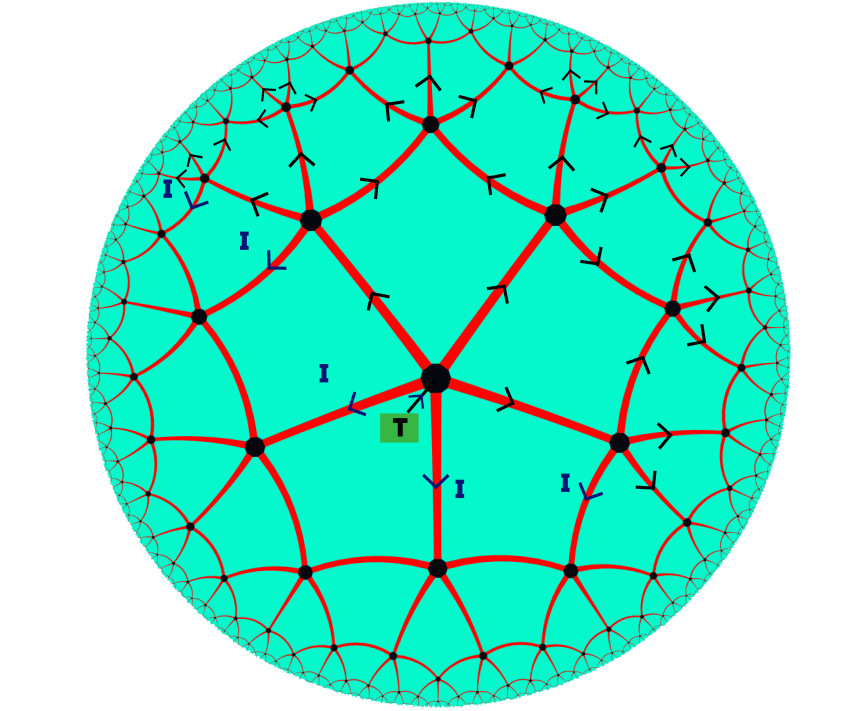}
         \caption{Pushing an operator $T$ to a connected boundary region. The reverse process is the greedy algorithm. The boundary region is chosen such that the central tensor only just lies within the causal wedge, as determined by the greedy algorithm.}
         \label{fig:recont}
     \end{subfigure}
     \hfill
     \begin{subfigure}[t]{0.48\textwidth}
\includegraphics[width=\linewidth,height=0.25\textheight,keepaspectratio]{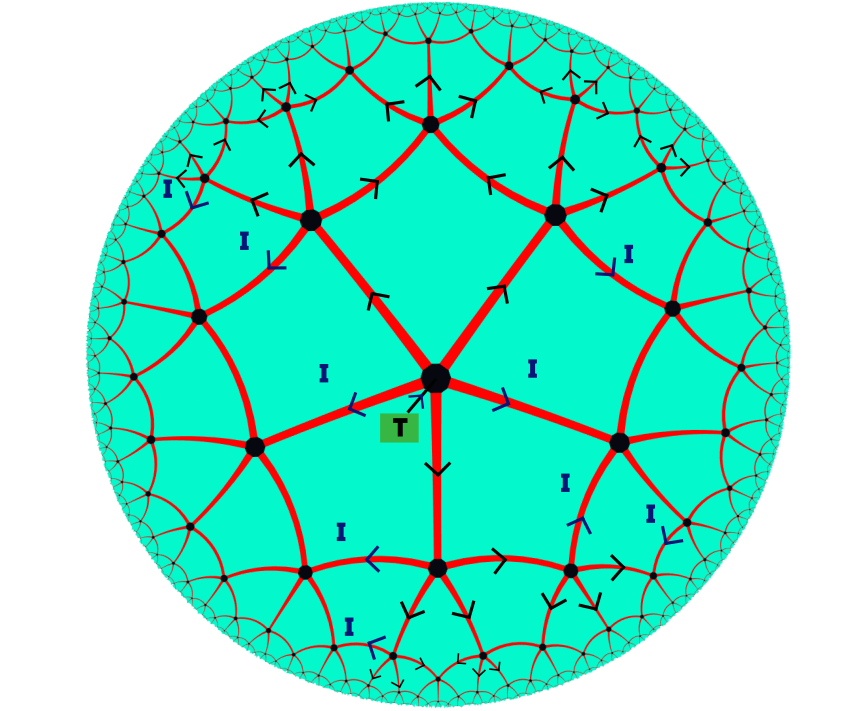}   
        \caption{Pushing an operator $T$ to a disconnected boundary region. The reverse process is the greedy algorithm. The boundary region is chosen such that the central tensor only just lies within the entanglement wedge, as determined by the greedy algorithm.}
        \label{fig:disrecont}
     \end{subfigure}
     \caption{Pushing of bulk operator in the HaPPY code tensor network following \cite{Pastawski_2015}. In the figure, the process is terminated at a finite layer cutoff. Similar process works for the 13-sided code and the 17-sided code tensor networks.}
   \end{figure*}

As discussed in Section \ref{sec:chec}, we can construct a tensor network using  $n$ qudit AME states, where each tensor is represented by a regular $(n-1)$ sided polygon with legs coming out of its sides and 1 leg coming out of its center. The central tensor can be interpreted as a $[[n-1,1]]$ code mapping the bulk leg to the side legs. A side leg of the central tensor serves as an input to the connected tensor in the subsequent layer, along with that tensor's bulk leg. Because of the $\{x,4\}$ tiling a tensor can be connected to at most two tensors in the previous layer and hence can have at most three input legs. Hence for the 13-sided code and 17-sided code every tensor is a valid isometry and the entire tensor network can thus be interpreted as an error-correcting code from all the bulk legs to the boundary legs. Suppose we apply an operator A on the central bulk qudit. By iteratively performing operator pushing, we can push this operator to the boundary legs. Equivalently, we are writing the logical operator acting on the bulk qudit in terms of physical operators acting on the boundary qudits. For an error correcting code with distance $d$, there exists no logical Pauli operator which is supported on $d-1$ physical qudits \cite{article}. Using the cleaning lemma \cite{Jochym, BenYosh, Bravyi_2009}, we can then state that for a $[[n-k,k,\lfloor\frac{n}{2}\rfloor+1-k]]$ stabilizer code built from an $n$-qudit AME stabilizer state \cite{Huber2020quantumcodesof,QWE} using the procedure mentioned in Section \ref{subsec:SsSc}, every logical operator can be supported within any $n-\lfloor\frac{n}{2}\rfloor$ physical qudits with $\mathds{I}$ acting on the rest. Thus, a logical operator acting on the bulk leg, along with the operators acting on the side legs connected to the tensors of the previous layer, can be pushed to the remaining outward legs such that they have support only within $n-\lfloor\frac{n}{2}\rfloor$ physical qudits. This process of operator pushing is continued iteratively till we reach the boundary.
Erasure of any boundary qudits on which the resulting operator has no support does not affect this representation of the operator. Thus, the logical operator acting on the central bulk leg can be reconstructed on the part of the boundary where the pushed operator has non-trivial support. This
reconstruction is not unique, since different pushing choices can give representations supported on different boundary regions. This is exactly where quantum error correction and the concept of erasure errors come into play. It is explained in more detail in \cite{Almheiri_2015}. See Fig. \ref{fig:recont} for an example in the HaPPY code tensor network. The legs onto which the bulk operator is pushed need not be adjacent. When they are not adjacent, the operator is pushed onto disconnected regions of the boundary (See Fig. \ref{fig:disrecont}).\par 
 Given a boundary region, we can also identify the corresponding bulk region, whose operators can be reconstructed on that boundary region. This can be done by a procedure called the greedy algorithm, which is also connected to the discrete version of the Ryu-Takayanagi (RT) formula applicable for the tensor network model. These are described in detail in \cite{Pastawski_2015} and the proof of the discrete RT formula uses the fact a tensor has even number of legs, i.e., $n=2m$. Consider a tensor with total $n-1$ legs coming out of its sides and $1$ leg in the bulk that is adjacent to the boundary. Suppose the chosen boundary region contains at least $\lceil \frac{n}{2}\rceil$ of the tensor's side legs. Then we push the boundary past that tensor, so that it instead cuts the tensor's remaining side legs. After doing this for all tensors adjacent to the original boundary region, we repeat the procedure for the tensors which are now adjacent to the pushed boundary. We continue this until the boundary can no longer advance into the bulk. The resulting boundary, which cuts through the bulk, is called the greedy geodesic. Note that this process is exactly the reverse of the operator pushing algorithm. Hence any operator acting on a bulk qudit located between the greedy geodesic and the initial boundary region we started the greedy algorithm with can be pushed to a subset of that boundary region. If the boundary region in the greedy algorithm is connected, then the bulk region encapsulated by the boundary and the greedy geodesic is known as the causal wedge, and if it is disconnected, then it is known as the entanglement wedge.\par We can divide the tensor network into layers according to their distance from the central tensor. For example, the central tensor is the $0-th$ layer. The tensors connected directly to the $0-th$ layer form the 1st layer, and the tensors connected directly to the tensors on the 1st layer(except the one in the 0th layer) form the 2nd layer, and so on. Note that the greedy algorithm does not necessarily proceed layer by layer. It is possible for a scenario where the boundary will push past a tensor in the $k-th$ layer only after it has pushed past certain tensors in the $(k-1)-th$ layer, since before that the region may not contain the required number of that tensor's legs. A more restrictive model is called the hierarchical recovery model. Here the condition for pushing the boundary past a tensor is same as in the greedy algorithm, but the procedure is strictly layer-wise, i.e, the boundary can't push past a tensor in an outer layer  using the legs made available to it by pushing past a tensor in an inner layer. Both these processes are described in detail in \cite{Pastawski_2015}. Clearly, the bulk region of the hierarchical recovery model is contained in the bulk region accessible by the greedy algorithm.\par
   Note that since the holographic code is discrete the area of the bulk reconstructed by a given boundary region is not invariant under translations of that boundary. In particular, the causal/entanglement wedge of a given initial boundary may contain the central tensor, while that of a translated boundary may not. Next, we study the minimum number of connected boundary spins, $N_A$, required such that greedy algorithm reaches the central qudit irrespective of translations. In AdS/CFT, reconstructing a bulk operator at the center requires a connected boundary region covering more than a fraction $f_c=1/2$ of the boundary \cite{Pastawski_2015, Almheiri_2015}. It was shown in \cite{Pastawski_2015}, that for the HaPPY code-like tensor network, having a $\{5,4\}$ tiling, this value in the asymptotic limit is 
   \begin{equation}
       f^{\text{worst}}=\frac{\mathcal{N}_A}{\mathcal{N}_{\text{boundary}}}=0.724
   \end{equation}
   This is called \textit{``worst"} because with this many connected boundary qudits, the center can always be reconstructed, regardless of which connected boundary region is chosen. Since the tensor network is discrete, this is not the smallest number of connected boundary which can be used to reconstruct the center. If the boundary region is chosen cleverly, the center can be reconstructed with fewer qudits. The corresponding minimal fraction is \cite{Pastawski_2015}
   \begin{equation}
       f^{\text{best}}=\frac{\mathcal{N}_A}{\mathcal{N}_{\text{boundary}}}=0.524
   \end{equation}
   For a modified version of the HaPPY code built from alternating pentagons and hexagons, which performs better, these values are \cite{Pastawski_2015}
   \begin{equation}
       f^{\text{worst}}=\frac{\mathcal{N}_A}{\mathcal{N}_{\text{boundary}}}=0.622
   \end{equation}
   \begin{equation}
       f^{\text{best}}=\frac{\mathcal{N}_A}{\mathcal{N}_{\text{boundary}}}=0.422
   \end{equation}
We show in Appendix \ref{sec:a4} that for the 13-sided code and the 17-sided code these values are
\begin{equation}
       f^{\text{worst}}_{13}=\frac{\mathcal{N}_A}{\mathcal{N}_{\text{boundary}}}=0.546225
   \end{equation}
\begin{equation}
       f^{\text{best}}_{13}=\frac{\mathcal{N}_A}{\mathcal{N}_{\text{boundary}}}=0.469302
   \end{equation}
\begin{equation}
       f^{\text{worst}}_{17}=\frac{\mathcal{N}_A}{\mathcal{N}_{\text{boundary}}}=0.533634
   \end{equation}
\begin{equation}
       f^{\text{best}}_{17}=\frac{\mathcal{N}_A}{\mathcal{N}_{\text{boundary}}}=0.47481
   \end{equation}   
Observe that the $f^{\text{worst}}$ for the 13-sided code is closer to the ideal value of 0.5 than both the HaPPY code and its modified version, and that for the 17-sided code is closer still. Furthermore, the spread $f^{\text{worst}}-f^{\text{best}}$, which measures how strongly the reconstruction depends on the position of the boundary region, is $0.200$ for both the HaPPY code and its modified version, but $0.077$ for the 13-sided code and $0.059$ for the 17-sided code. This trend is expected as a larger number of side legs per tensor reduces the ``discreteness'' of the model, so the connected (causal-wedge) reconstruction of the central qudit approaches the continuum behaviour, in which half of the boundary suffices irrespective of where that half is placed. Also note that the no-cloning theorem requires $f^{\text{worst}}+f^{\text{best}}>1$. This is because if $Q$ is the best case boundary region and $f^{\text{worst}}\leq1-f^{\text{best}}$, then it would be possible to reconstruct the central qudit using both $Q$ and $Q^c$. This would violate the no-cloning theorem as then we would have two copies of the unknown central qudit. Both the 17-sided code and 13-sided code satisfy this: $f^{\text{worst}}_{13}+f^{\text{best}}_{13}=1.015527$ and $f^{\text{worst}}_{17}+f^{\text{best}}_{17}=1.008444$
\section{Erasure threshold}
\label{sec:ET}
In this section, we study how much boundary region is required to reconstruct the center when it is not required to be connected, i.e., how large the boundary region must be for the entanglement wedge to reach deep into the bulk and include the central tensor. If we used greedy algorithm on each connected region of the boundary separately, then only a very small portion of the bulk would be recovered. However, if we use greedy algorithm collectively on all the disconnected boundaries, then it is possible to reach very deep in the bulk. Another way to look at this is to assume independent and identically distributed (i.i.d.) erasures on each boundary qudit, with probability $\epsilon$. This generally leads to the breaking up of the boundary in several tiny connected regions. Applying greedy algorithm individually to each region cannot reach deep in the bulk. It was shown in \cite{Pastawski_2015} that for a variant of the HaPPY code in which only the central tensor is a pentagon (1 bulk leg and 5 side legs), and the rest of the tensors are hexagons (no bulk legs and 6 side legs), there exists a threshold $\epsilon_c$ such that for all $\epsilon<\epsilon_c$, the central bulk qudit can be recovered with a probability that tends to 1 as the radius of the bulk, i.e., the number of layers of the tiling increases. In particular, the probability of failure decays doubly exponentially with the radius of the bulk. For this modified holographic code with n layers the probability of erasure of the central tensor satisfies
\begin{equation}
\label{eq:threshold}
\begin{aligned}
&\epsilon_n \leq \epsilon_c\left(\frac{\epsilon}{\epsilon_c}\right)^{\lambda^n},\\
\end{aligned}
\end{equation}
where $\epsilon_c=\frac{1}{12}$ and $\lambda=\frac{1+\sqrt{5}}{2}$, and $\epsilon_n$ is the probability that a tensor at the $n-th$ layer counted from the boundary, i.e., the central tensor, is erased. Note that the numbering of the layers is reverse of how it was in the Section \ref{subsec:Rbo}; the boundary tensors are layer 0 and the central tensor is layer n. 
A detailed derivation can be found in \cite{Pastawski_2015}, where the authors use the hierarchical recovery model, for which the entanglement wedge is contained in the greedy entanglement wedge, hence providing an upper bound to the erasure probability. This derivation constructively proves only the existence of an erasure threshold $\epsilon_c$ and does not actually calculate its true value. The true value may be larger and it was numerically estimated to be 0.48 in \cite{Pastawski_2015}.\par An erasure threshold does not exist for the original HaPPY code. In particular, there are a fixed number of boundary legs (four in the case of HaPPY code), independent of the number of layers, which if erased always lead to the erasure of the central qudit, even if we have access to the rest of the boundary \cite{Pastawski_2015}. This is a problem as we would expect that having access to large number of boundary qudits should be able to reconstruct the center. Furthermore, erasure of fixed number of  $l$ boundary legs occurs with a fixed probability $\epsilon^l$. The true probability of failing to recover the central qudit will therefore be at least $\epsilon^l$. This does not match with the expectation that applying greedy algorithm collectively on disconnected boundary regions performs much better than applying it individually on each disconnected island.\par
In Appendix \ref{sec:a5}, we first show for the 13-sided code and the 17-sided code that there are no such constant number of boundary legs whose erasure prevents the reconstruction of the central tensor. We then show that the erasure probabilities for the central bulk qudit of the 13-sided code and the 17-sided code also decay doubly exponential similar to Eq. (\ref{eq:threshold}), and thus prove the existence of an erasure threshold. In particular, we prove the following theorems:
\begin{theorem}
\label{thm:13thresh}
    For a 13-sided code with $n$ layers, there exists an erasure threshold $\epsilon_c$ such that for iid erasures of boundary legs occurring with probability $\epsilon<\epsilon_c$, the probability $\epsilon_n$ of the central tensor being erased satisfies \begin{equation}
    \label{eq:doubleexp13}
        \epsilon_n\leq \epsilon_c\Big(\frac{\epsilon}{\epsilon_c}\Big)^{\lambda^n}
    \end{equation}
    Here $\epsilon_c=\frac{1}{70}$ and $\lambda=\frac{1+\sqrt{5}}{2}$
\end{theorem}
\begin{theorem}
\label{thm:17thresh}
    For a 17-sided code with $n$-layers, there exists an erasure threshold $\epsilon_c$ such that for iid erasures of boundary legs occurring with probability $\epsilon<\epsilon_c$, the probability $\epsilon_n$ of the central tensor being erased satisfies \begin{equation}
    \label{eq:doubleexp17}
        \epsilon_n\leq \epsilon_c\Big(\frac{\epsilon}{\epsilon_c}\Big)^{\lambda^n}
    \end{equation}
    Here $\epsilon_c=\frac{1}{117}$ and $\lambda=\frac{1+\sqrt{5}}{2}$
\end{theorem}
These erasure thresholds are not the true values. They simply prove that an erasure threshold exists. 

\section{Conclusion}
\label{sec:conclus}

In this paper, we have first developed an algorithm to find prime dimensional $2m$-qudit graph states that can be used to construct holographic codes. For this, we proved the necessary and sufficient condition on an $n$-qudit (of prime dimension p) graph state such that the codewords of the corresponding $[[n-1,1]]_p$ error correcting code are invariant under cyclic permutations in Section \ref{subsec:Cecc}. In Section \ref{subsec:Ags} we also provided an alternative proof of the necessary and sufficient condition of \cite{helwig2013absolutelymaximallyentangledqudit} for a graph to be AME. The proof is along the lines of \cite{Fattal} and it is generalized to prime-dimensional qudits. The algorithm first generates all $2m$-qudit graph states for which the codewords of the $[[2m-1,1]]_p$ error correcting code are invariant under cyclic permutations. From these states, the algorithm filters out the states which are not absolutely maximally entangled using Theorem~\ref{theorem:AMEgraphog}. The number of states for which the AME condition has to be tested can be reduced by using the observations mentioned in Section \ref{subsec:Phc}. Since the number of states that satisfy the cyclic permutation criterion grows rapidly with $m$ and $p$, the search becomes computationally expensive beyond certain values of $m$ and $p$. However, for large values of $m$ and $p$, if additional structural constraints on the adjacency matrix are known a priori, the search space for AME states could be reduced. We have found that for $2m=6$, and any prime $p$, such a graph state exists if and only if $a\neq 0$ and $b_1\neq b_2$. Furthermore, we have identified several graph states for $2m=14$, and $2m=18$, as summarized in Table~\ref{tab:holographic_states}, which can be used to build a holographic code. These solutions also display a notable structure. For $2m=14$ with $p=5$ and $7$, all generating vectors obey $b_1=b_3=b_4\neq b_2=b_5=b_6$. This is no longer true of every solution at $p=11$, although every choice of vector following this pattern still yields an admissible matrix. Similarly, for $2m=18$ with $p=5$, $7$, and $11$, the generating vectors satisfy $b_1=b_2=b_4=b_8\neq b_3=b_5=b_6=b_7$. Whether these patterns persist for larger primes, or whether solutions without them appear, remains an open question. These families of states provide several new candidates to construct holographic codes. The construction of the holographic code is given in Section \ref{sec:chec}. 
We then studied several properties of two families of holographic codes built from the $2m=14$ tensor and the $2m=18$ tensor in Section \ref{subsec:Rbo}. These properties are not dependent on the local dimension of the qudits but rather the number of legs of a tensor and the chosen tiling. The rates of these holographic codes are much smaller than the HaPPY code, which is expected because there are more boundary legs in the 13-sided code ($2m=14$) and the 17-sided code ($2m=18$) as compared to the HaPPY code. We also computed the best case and worst case ratio of connected boundary qudits needed to reconstruct the central bulk qudit to the total number of boundary qudits. In the worst case scenario the values for the 13-sided and 17-sided codes are closer to the lower bound of 0.5 than those of both the HaPPY code and its modified version. Moreover, the gap between the best-case and worst-case fractions is smaller for these codes. This improvement is due to the finer resolution of the 13 and 17 sided tensor's boundary. Interestingly, note that the no-cloning theorem requires $f^{\text{worst}}+f^{\text{best}}>1$. Suppose $Q$ is the best case boundary region which can reconstruct the center with ratio of legs equal to $f^{\text{best}}$. Then the center should not be reconstructible with the boundary region $Q^{c}$ which implies $1-f^{\text{best}}<f^{\text{worst}}$. We see that this is satisfied for both the 13-sided and 17-sided codes. A better value for the worst and best case does not guarantee the existence of an erasure threshold. We show in Section \ref{sec:ET} that unlike the HaPPY code, the 13-sided and the 17-sided codes do not have a fixed number of boundary legs whose erasure always causes erasure of the central bulk qudit. We prove that an erasure threshold exists for these holographic codes. The thresholds obtained here are lower bounds on the true values, since their purpose is to constructively prove its existence rather than to compute the exact threshold. \par In terms of future work, it would be interesting to generalize the cyclic permutation condition for qudits of prime-power dimension $p^k$ and general composite dimension, where $p$ is prime and $k$ is a positive integer, in order to extend the present results beyond the prime-dimensional setting. It would also be of independent interest to investigate if other perfect tensors exist for higher values of $n$ and $p$ satisfying the cyclic permutation condition, since these could be used to build new holographic codes. Finally, the identified states could be used to construct more holographic codes, whose properties could then be studied.

\section{Data availability}
\label{sec:data}
The Python code and results can be found at \href{https://github.com/ArjunShettigar-physics/AME-cyclicperm_code}{https://github.com/ArjunShettigar-physics/AME-cyclicperm\_code}
\section{Acknowledgment}
S.D. would like to acknowledge the financial support from Anusandhan National Research Foundation (ANRF) under the MATRICS scheme (Grant No. [ANRF/ARGM/2025/002511/TS)]);  Ministry of Education, Government of India under the SPARC program (Project Code: [SPARC/2025-2026/P4086]) and National Quantum Mission under Quantum Algorithms Technical Group (TPN No.: 136428). A.D.S. thanks Dr. Sowrabh Sudevan for helpful initial discussions, Mr. Shreeyesh Chaudhari for help in improving the Python codes, and Mr. Mandar Tijare for generating the $\{13,4\}$ and $\{17,4\}$ tilings by running a modified version of the KaleidoTile program on his MacBook. We acknowledge the support provided by the Kepler Computing facility, maintained by the Department of Physical Sciences, IISER Kolkata, for various computational needs.\\ \textit{AI statement:} Claude Sonnet 4.6 and 5.5, ChatGPT (GPT5 and GPT5-mini) helped with writing the Python codes. The final codes have been verified by the authors. Claude Sonnet 5.5 was used to modify the source code of KaleidoTile \cite{KT} to generate the \{13,4\} and \{17,4\} tilings in Figs. \ref{fig:13code} and \ref{fig:17code}, as the original program does not support values above 9. The figures were generated using the modified KaleidoTile program.

\appendix
\renewcommand{\thesection}{A\arabic{section}}
\section{Proof for $2m=4$, $8$, $10$, $12$}
\label{sec:a1}
All elementary row operations are performed modulo $p$, where $p$ is any prime.

\subsection{For $2m=4$}

 The adjacency matrix for $2m=4$ satisfying Theorem 2 is
      \begin{equation}
\left(\begin{array}{cccc}
0 & a & a & a  \\
a& 0 & b & b  \\
a& b& 0 & b  \\
a& b& b& 0  \\
\end{array}\right)
\end{equation}
\text{Here } $a\neq 0$, \text{and } $a$\text{, }$b\in \mathds{Z}_p$
The $2\times 2$ submatrix formed by rows $B=\{1,2\}$ and columns $C=\{3,4\}$ is 
\begin{equation}
\left(\begin{array}{cc}
a & a  \\
b & b  \\
\end{array}\right)
\end{equation}
This matrix does not have full row rank (i.e., rank 2) for any prime $p$ as the rows are linearly dependent. Therefore, by Theorem 1, the corresponding graph state is not maximally entangled with respect to this bipartition, and hence is not an $AME$ state.
\subsection{For $2m=8$}
 The adjacency matrix for $2m=8$ satisfying Theorem 2 is
      \begin{equation}
\left(\begin{array}{cccccccc}
0 & a & a & a &a&a&a&a  \\
a& 0 & b & c&d&d&c&b  \\
a& b& 0 & b & c&d&d&c  \\
a& c& b& 0& b & c&d&d \\
a& d& c& b&0& b & c&d \\
a& d& d& c&b&0& b & c \\
a& c& d& d&c&b&0& b  \\
a& b& c& d&d&c&b&0 \\
\end{array}\right)
\end{equation}
\text{Here } $a\neq 0$, \text{and } $a$\text{, }$b$\text{, }$c\in \mathds{Z}_p$
The $4\times 4$ submatrix formed by rows $B=\{1,2,3,4\}$ and columns $C=\{5,6,7,8\}$ is 
\begin{equation}
\left(\begin{array}{cccc}
a & a&a&a  \\
d & d&c&b  \\
c&d & d&c  \\
b&c&d & d \\
\end{array}\right)
\end{equation}
\begin{itemize}
    \item \textbf{Step 1:}
    
    Using elementary row operations, we can replace $a$ with 1 and $d$ with 0. With a slight abuse of notation, we continue to denote the transformed variables by $b$ and $c$ after this step. While eliminating $d$, the numerical values of these variables will change; however, since all calculations are performed modulo $p$, we do not relabel the variables. The submatrix then becomes
    \begin{equation}
\left(\begin{array}{cccc}
1 & 1&1&1  \\
0 & 0&c&b  \\
c&0 & 0&c  \\
b&c&0 & 0 \\
\end{array}\right)
\end{equation}
    \item \textbf{Step 2:}
    If $c=0$, then the submatrix is not full rank. Suppose $c\neq0$.
    Perform the following row operations:
    \begin{align}
R_3 &\to R_3 - c \cdot R_1, \\
R_4 &\to R_4 - b \cdot R_1, \\
R_2 &\leftrightarrow R_3, \\
R_2 &\to (-c)^{-1} R_2, \\
R_4 &\to R_4 - (c-b) \cdot R_2.
\end{align}
 
After the above row operations, the matrix reduces to:
 
\begin{equation}
M = \begin{pmatrix}
1 & 1 & 1 & 1 \\
0 & 1 & 1 & 0 \\
0 & 0 & c & b \\
0 & 0 & -c & -b
\end{pmatrix}
\end{equation}
\end{itemize}
This matrix does not have full row rank (i.e., rank 4) for any prime $p$ as the last two rows are linearly dependent. Therefore, by Theorem 1, the corresponding graph state is not maximally entangled with respect to this bipartition, and hence is not an $AME$ state.
\subsection{For $2m = 10$}

The adjacency matrix for $2m = 10$ satisfying Theorem~2 is

\begin{equation}
\begin{pmatrix}
0 & a & a & a & a & a & a & a & a & a \\
a & 0 & b & c & d & e & e & d & c & b \\
a & b & 0 & b & c & d & e & e & d & c \\
a & c & b & 0 & b & c & d & e & e & d \\
a & d & c & b & 0 & b & c & d & e & e \\
a & e & d & c & b & 0 & b & c & d & e \\
a & e & e & d & c & b & 0 & b & c & d \\
a & d & e & e & d & c & b & 0 & b & c \\
a & c &d & e & e & d & c & b & 0 & b \\
a & b & c & d & e & e & d & c & b & 0
\end{pmatrix}
\end{equation}

Here $a \neq 0$, and $a, b, c, d, e \in \mathds{Z}_p$. The $5 \times 5$ submatrix formed by rows $B = \{1, 2, 3, 5, 8\}$ and columns $C = \{4, 6, 7, 9, 10\}$ is

\begin{equation}
\begin{pmatrix}
a & a & a & a & a \\
c & e & e & c & b \\
b & d & e & d & c \\
b & b & c & e & e \\
e & c & b & b & c
\end{pmatrix}
\end{equation}
\begin{itemize}
    
\item \textbf{Step 1:}

Using elementary row operations, we can replace $a$ with 1 and $e$ with 0. With a slight abuse of notation, we continue to denote the transformed variables by $b$, $c$, and $d$ after this step. While eliminating $e$, the numerical values of these variables will change; however, since all calculations are performed modulo prime $p$, we do not relabel the variables. The submatrix then becomes

\begin{equation}
\label{eq:5x5}
\begin{pmatrix}
1 & 1 & 1 & 1 & 1 \\
c & 0 & 0 & c & b \\
b & d & 0 & d & c \\
b& b & c & 0 & 0 \\
0 & c & b & b & c
\end{pmatrix}
\end{equation}
\item \textbf{Step 2:}

(Assuming $c\neq 0$)
Perform the following row operations:

\begin{align}
R_2 &\to R_2 - c \cdot R_1, \\
R_3 &\to R_3 - b \cdot R_1, \label{eq:astep1}\\
R_4 &\to R_4 - b \cdot R_1, \label{eq:astep2}\\
R_2 &\leftrightarrow R_5, \\
R_3 &\leftrightarrow R_5, \\
R_4 &\leftrightarrow R_5, \\
R_2 &\to c^{-1} R_2.
\end{align}
 
After the above row operations, the submatrix reduces to:
 
\begin{equation}
\begin{pmatrix}
1 & 1 & 1 & 1 & 1 \\
0 & 1 & bc^{-1} & bc^{-1} & 1 \\
0 & -c & -c & 0 & b-c \\
0 & d-b & -b & d-b & c-b \\
0 & 0 & c-b & -b & -b
\end{pmatrix}
\end{equation}

\item \textbf{Step 3:}

Since the first column is fully reduced, we now focus on the lower-right $4\times 4$ matrix:
\begin{equation}
\begin{pmatrix}

 1 & bc^{-1} & bc^{-1} & 1 \\
 -c & -c & 0 & b-c \\
 d-b & -b & d-b & c-b \\
 0 & c-b & -b & -b
\end{pmatrix}
\end{equation}
Perform the following row operations:
\begin{align}
R_2 &\to R_2 + c \cdot R_1, \\
R_3 &\to R_3 + (b-d) \cdot R_1
\end{align}
After the above row operations, the submatrix reduces to:
\begin{equation}
\begin{pmatrix}

 1 & bc^{-1} & bc^{-1} & 1 \\
 0 & b-c & b & b \\
 0 & -b+(b-d)bc^{-1} & (b-d)(bc^{-1}-1) & c-d \\
 0 & c-b & -b & -b
\end{pmatrix}
\end{equation}

Rows $R_2$ and $R_4$ are always linearly dependent. 
\item \textbf{Step 2*:} If $c=0$, then performing steps \ref{eq:astep1} followed by \ref{eq:astep2} gives
\begin{equation}
\label{eq:5x5other}
\begin{pmatrix}
1 & 1 & 1 & 1 & 1 \\
0 & 0 & 0 & 0 & b \\
0 & d-b & -b & d-b & -b \\
0& 0 & -b & -b & -b \\
0 & 0 & b & b & 0
\end{pmatrix}
\end{equation}
Clearly rows $R_2$, $R_4$ and $R_5$ are linearly dependent.
\end{itemize}
Hence the $5\times 5$ matrix in Eq. \ref{eq:5x5} does not have full row rank (i.e., rank 5) for any prime $p$. Therefore, by Theorem 1, the corresponding graph state is not maximally entangled with respect to this bipartition, and hence is not an $AME$ state. 
\subsection{For $2m = 12$}

The adjacency matrix for $2m = 12$ satisfying Theorem~2 is
 
\begin{equation}
\left(\begin{array}{cccccccccccc}
0 & a & a & a & a & a & a & a & a & a & a & a \\
a & 0 & b & c & d & e & f & f & e & d & c & b \\
a & b & 0 & b & c & d & e & f & f & e & d & c \\
a & c & b & 0 & b & c & d & e & f & f & e & d \\
a & d & c & b & 0 & b & c & d & e & f & f & e \\
a & e & d & c & b & 0 & b & c & d & e & f & f \\
a & f & e & d & c & b & 0 & b & c & d & e & f \\
a & f & f & e & d & c & b & 0 & b & c & d & e \\
a & e & f & f & e & d & c & b & 0 & b & c & d \\
a & d & e & f & f & e & d & c & b & 0 & b & c \\
a & c & d & e & f & f & e & d & c & b & 0 & b \\
a & b & c & d & e & f & f & e & d & c & b & 0
\end{array}\right)
\end{equation}
 
Here $a \neq 0$, and $a, b, c, d, e, f \in \mathds{Z}_p$. The $6 \times 6$ submatrix formed by rows $B = \{1, 2, 3, 4, 5, 6\}$ and columns $C = \{7, 8, 9, 10, 11, 12\}$ is
 
\begin{equation}
\begin{pmatrix}
a & a & a & a & a & a \\
f & f & e & d & c & b \\
e & f & f & e & d & c \\
d & e & f & f & e & d \\
c & d & e & f & f & e \\
b & c & d & e & f & f
\end{pmatrix}
\end{equation}
 \begin{itemize}
     
\item \textbf{Step 1:}
 
Using elementary row operations, we can replace $a$ with 1 and $f$ with 0. With a slight abuse of notation, we continue to denote the transformed variables by $b$, $c$, $d$, and $e$ after this step. While eliminating $f$, the numerical values of these variables will change; however, since all calculations are performed modulo $p$, we do not relabel the variables. The submatrix then becomes
 
\begin{equation}
\label{eq:6x6}
\begin{pmatrix}
1 & 1 & 1 & 1 & 1 & 1 \\
0 & 0 & e & d & c & b \\
e & 0 & 0 & e & d & c \\
d & e & 0 & 0 & e & d \\
c & d & e & 0 & 0 & e \\
b & c & d & e & 0 & 0
\end{pmatrix}
\end{equation}
\item \textbf{Step 2:}

Perform the following row operations:
\begin{align}
R_3 &\to R_3 - e \cdot R_1, \\
R_4 &\to R_4 - d \cdot R_1, \\
R_5 &\to R_5 - c \cdot R_1, \\
R_6 &\to R_6 - b \cdot R_1, 
\end{align}
After the above row operations, the submatrix reduces to:
\begin{equation}
\begin{pmatrix}
1 & 1 & 1 & 1 & 1 & 1 \\
0 & 0 & e & d & c & b \\
0 & -e & -e & 0 & d-e & c-e \\
0 & e-d & -d & -d & e-d & 0 \\
0 & d-c & e-c & -c & -c & e-c \\
0 & c-b & d-b & e-b & -b & -b
\end{pmatrix}
\end{equation}
\item \textbf{Step 3:}
(Assuming $e\neq 0$)
Since the first column is fully reduced, we now focus on the lower-right $5\times 5$ matrix:
\begin{equation}
\label{eq:S36}
\begin{pmatrix}
  0 & e & d & c & b \\
  -e & -e & 0 & d-e & c-e \\
 e-d & -d & -d & e-d & 0 \\
 d-c & e-c & -c & -c & e-c \\
 c-b & d-b & e-b & -b & -b
\end{pmatrix}
\end{equation}
Perform the following row operations:
\begin{align}
R_1 &\leftrightarrow R_2\\
R_1 &\to (-e)^{-1}\cdot R_1\\
R_3 &\to R_3 + (d-e) \cdot R_1,\\
R_4 &\to R_4 + (c-d) \cdot R_1,\\
R_5 &\to R_5 + (b-c) \cdot R_1,
\end{align}
After the above row operations, the submatrix reduces to:
{
\begin{equation}
\left(\begin{array}{ccccc}

  1 & 1 & 0 & d(-e)^{-1}+1 & c(-e)^{-1}+1 \\\\
  0 & e & d & c & b \\\\
 0 & -e & -d & d(-e)^{-1}(d-e) & (d-e)(1+c(-e)^{-1}) \\\\
 0 & e-d & -c & d(-1-d(-e)^{-1} & (e-c)+(c \\
 &&&+(-e)^{-1}c)&-d)\cdot(c(-e)^{-1}+1)
 \\\\
 0 & d-c & e-b & -b+(b & -b+(b\\
 &&&-c)(d(-e)^{-1}+1)&-c)(c(-e)^{-1}+1)
\end{array}\right)
\end{equation}
}
\item \textbf{Step 4:}

Since the first column is fully reduced, we now focus on the lower-right $4\times 4$ matrix:
\begin{equation}
\left(\begin{array}{cccc}

   e & d & c & b \\\\
  -e & -d & d(-e)^{-1}(d-e) & (d-e)(1+c(-e)^{-1}) \\\\
  e-d & -c & d(-1-d(-e)^{-1} & (e-c)+(c \\
 &&+(-e)^{-1}c)&-d)\cdot(c(-e)^{-1}+1)
 \\\\
  d-c & e-b & -b+(b & -b+(b\\
 &&-c)(d(-e)^{-1}+1)&-c)(c(-e)^{-1}+1)
\end{array}\right)
\end{equation}
Perform the following row operations:
\begin{align}
R_1 &\to e^{-1}\cdot R_1\\
R_2 &\to R_2 + e \cdot R_1,\\
R_3 &\to R_3 + (d-e) \cdot R_1,\\
R_4 &\to R_4 + (c-d) \cdot R_1,\\
R_3 &\to R_3 +R_2,\\
R_4 &\to R_4 +R_3
\end{align}
After the above row operations and using the fact that $(-e)^{-1}=-e^{-1}$, since all calculations are in the prime field $\mathds{Z}_p$, the submatrix reduces to:
\begin{equation}
\left(\begin{array}{cccc}

   1 & de^{-1} & ce^{-1} & be^{-1} \\\\
  0 & 0 & c+d & b+c-e \\
  &&+d^2(-e)^{-1}&+d+cd(-e)^{-1}
  \\\\
  0 & -c-d & 0 & c-c^2e^{-1} \\
 &+d^2e^{-1}&&+bde^{-1}
 \\\\
  0 & -b-c+e & -c+c^2e^{-1} & 0\\
 &-d+cde^{-1}&-bde^{-1}&
\end{array}\right)
\end{equation}
\item \textbf{Step 5:}

Since the first column is fully reduced, we now focus on the lower-right $3\times 3$ matrix:
\begin{equation}
\left(\begin{array}{ccc}

   0 & c+d & b+c-e \\
  &-d^2e^{-1}&+d-cde^{-1}
  \\\\
   -c-d & 0 & c-c^2e^{-1} \\
 +d^2e^{-1}&&+bde^{-1}
 \\\\
   -b-c+e & -c+c^2e^{-1} & 0\\
 -d+cde^{-1}&-bde^{-1}&
\end{array}\right)
\end{equation}
Writing the independent entries as $x$, $y$, $z$, the matrix takes the form
\begin{equation}
\left(\begin{array}{ccc}

   0 & x & y \\
   -x & 0 & z \\
   -y & -z & 0\\
\end{array}\right)
\end{equation}
If any of these terms are 0 then it is clear that the rows will be linearly dependent. Suppose they are all non-zero.
Perform the following row operations:
\begin{align}
R_2 &\to -x^{-1}\cdot R_2\\
R_3 &\to R_3 + y \cdot R_2\\
R_3 &\to -z^{-1}x\cdot R_3
\end{align}
After the above row operations, the submatrix reduces to:
\begin{equation}
\left(\begin{array}{ccc}

   0 & x & y \\
   1 & 0 & -x^{-1}z \\
   0 & x & y\\
\end{array}\right)
\end{equation}
Since $R_1=R_3$ are same, the $6\times 6$ matrix in Eq. \ref{eq:6x6} does not have full row rank (i.e., rank 6) for any prime $p$. 
\item \textbf{Step 3*:}(Assuming e=0) 
Eq. \ref{eq:S36} becomes 
\begin{equation}
\label{eq:S36.1}
\begin{pmatrix}
  0 & 0 & d & c & b \\
  0 & 0 & 0 & d & c \\
 -d & -d & -d & -d & 0 \\
 d-c & -c & -c & -c & -c \\
 c-b & d-b & -b & -b & -b
\end{pmatrix}
\end{equation}
If $d=0$, then $R_3$ is a 0 row. Hence suppose $d\neq 0$. Perform the following row operations:
\begin{align}
    R_3 &\to -d^{-1}R_3\\
    R_3 &\leftrightarrow R_1\\
    R_3 &\leftrightarrow R_4\\
    R_3 &\leftrightarrow R_2\\
    R_3 &\leftrightarrow R_5\\
    R_2 &\to R_2+R_1\cdot(c-d)\\
    R_3 &\to R_3+R_1\cdot(b-c)\\
    R_2 &\to -d^{-1}*R_2\\
    R_3 &\to R_3+(c-d)\cdot R_2\\
    R_4 &\to R_4+R_3
\end{align}
If $c=d$, then $R_4=0$. Suppose $c\neq d$. Perform:
\begin{equation}
    R_5 \to d^{-1}(c-d)\cdot R_5
\end{equation}
    After performing the steps the submatrix becomes
    \begin{equation}
\label{eq:S71}
\begin{pmatrix}
  1 & 1 & 1 & 1 & 0 \\
  0 & 1 & 1 & 1 & cd^{-1} \\
 0 & 0 & -d & -d & -b+cd^{-1}(c-d) \\
 0 & 0 & 0 & c-d & cd^{-1}(c-d) \\
 0 & 0 & 0 & c-d & cd^{-1}(c-d)\\
\end{pmatrix}
\end{equation}
Since the last two rows are the same, the 6$\times$6 matrix in Eq. \ref{eq:6x6} does not have full rank.
\end{itemize}

Therefore, by Theorem 1, the corresponding graph state is not maximally entangled with respect to the bipartition, and hence is not an $AME$ state.

\section{Proof for $2m=6$}
\label{sec:a2}

For $2m=6$, an adjacency matrix satisfying Theorem 2 can be written as
\begin{equation}
\begin{pmatrix}
0 & a & a & a & a & a \\
a & 0 & b & c & c & b \\
a & b & 0 & b & c & c \\
a & c & b & 0 & b & c \\
a & c & c & b & 0 & b \\
a & b & c & c & b & 0
\end{pmatrix},
\label{S59}
\end{equation}
where $a,b,c \in \mathds{Z}_p$.

We show that the corresponding graph state is absolutely maximally entangled (AME), i.e., satisfies Theorem 1, if and only if
\[
a \neq 0 \quad \text{and} \quad b \neq c.
\]

\subsection*{Necessity}

If $a = 0$, the first qudit is completely disconnected from the rest, so the state cannot be maximally entangled.

Next, consider the case $b = c = k$. Take the bipartition $B = \{1,2,3\}$ and $C = \{4,5,6\}$. The associated submatrix is
\begin{equation}
\begin{pmatrix}
a & a & a \\
k & k & k \\
k & k & k
\end{pmatrix}.
\label{S60}
\end{equation}
The last two rows are identical, so it is never full rank. By Theorem 1, the state is therefore not maximally entangled across this bipartition, and hence not an AME state.

Thus, $a \neq 0$ and $b \neq c$ are necessary.

\subsection*{Sufficiency}

We now assume $a \neq 0$ and $b \neq c$, and show that the adjacency matrix follows Theorem 1. Using elementary row operations over $\mathds{Z}_p$, we rescale the first row so that $a = 1$. There are $\binom{6}{3} = 20$  bipartitions $B$ and $C$ of equal size. Since the adjacency matrix is symmetric, the submatrices corresponding to $\{B,C\}$ and $\{C,B\}$ are transposes of each other and hence have the same rank. It is therefore enough to check 10 bipartitions. Without loss of generality we can choose these bipartitions such that $1 \in B$. 
The bipartitions are:
\begin{enumerate}
    \item $B = \{1,2,3\}, \quad C = \{4,5,6\}$
    \item $B = \{1,2,4\}, \quad C = \{3,5,6\}$
    \item $B = \{1,2,5\}, \quad C = \{3,4,6\}$
    \item $B = \{1,2,6\}, \quad C = \{3,4,5\}$
    \item $B = \{1,3,4\}, \quad C = \{2,5,6\}$
    \item $B = \{1,3,5\}, \quad C = \{2,4,6\}$
    \item $B = \{1,3,6\}, \quad C = \{2,4,5\}$
    \item $B = \{1,4,5\}, \quad C = \{2,3,6\}$
    \item $B = \{1,4,6\}, \quad C = \{2,3,5\}$
    \item $B = \{1,5,6\}, \quad C = \{2,3,4\}$
\end{enumerate}
For each of these bipartitions, the corresponding $3 \times 3$ submatrix has first row $(1,1,1)$. We now perform the row operations
\[
R_i \to R_i - c R_1, \quad i\in\{2,3,4,5,6\}
\]
Writing $m = b - c$, which is nonzero by assumption, these operations eliminate $c$ and reduce every submatrix to a form depending only on $m$.

For the bipartition $B = \{1,2,3\}, \quad C = \{4,5,6\}$, the submatrix is:
\begin{equation}
\begin{pmatrix}
1 & 1 & 1 \\
0 & 0 & m \\
m & 0 & 0
\end{pmatrix}.
\label{S63}
\end{equation}
We perform the following row operations:
\begin{align}
 R_2 \to m^{-1} R_2,\\
 R_3 \to m^{-1} R_3,\\
 R_1\to R_1 - R_2 - R_3,\\
 R_1\leftrightarrow R_3,\\
 R_2\leftrightarrow R_3
\end{align}
The matrix reduces to the identity matrix, and hence has full rank.

For the bipartition $B = \{1,2,4\}, \quad C = \{3,5,6\}$, the submatrix is:
\begin{equation}
\begin{pmatrix}
1 & 1 & 1 \\
m & 0 & m \\
m & m & 0
\end{pmatrix},
\label{S64}
\end{equation}
which can be reduced to the identity matrix using the following row operations:
\begin{align}
     R_2\to -m^{-1}\cdot R_2\\R_3\to -m^{-1}\cdot R_3\\ R_2\to R_2+R_1\\R_3\to R_3+R_1\\ R_1\to R_1-R_2-R_3\end{align}

The submatrices corresponding to the remaining bipartitions differ from these only by permutations of columns, which do not affect the rank. Therefore, every $3 \times 3$ submatrix corresponding to a bipartition has full rank. Hence, the state is maximally entangled across all bipartitions and is therefore an AME state.

\begin{figure*}[!t]
     \centering
     \begin{subfigure}[t]{0.49\textwidth}
\includegraphics[width=\linewidth,height=0.25\textheight,keepaspectratio]{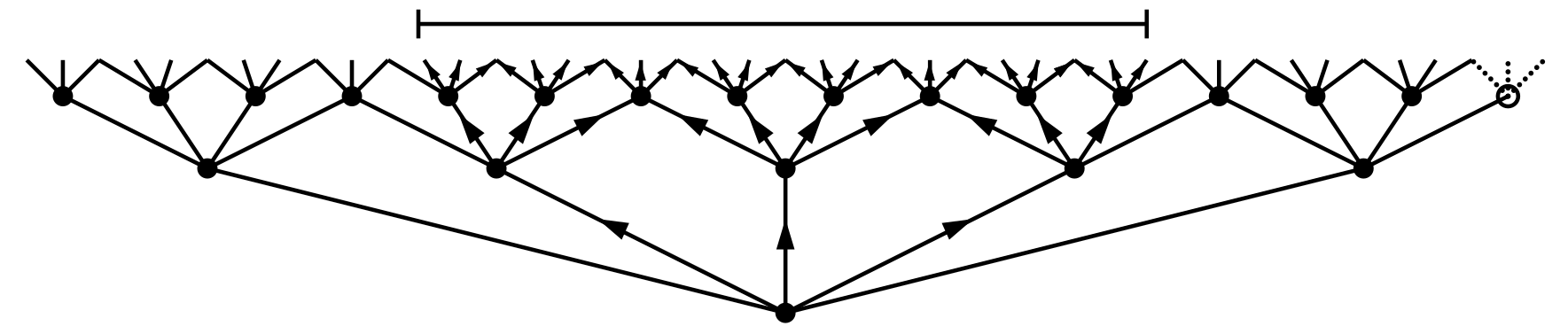}
         \caption{Best case boundary region}
         \label{fig:happybest}
     \end{subfigure}
     \hfill
     \begin{subfigure}[t]{0.49\textwidth}
\includegraphics[width=\linewidth,height=0.25\textheight,keepaspectratio]{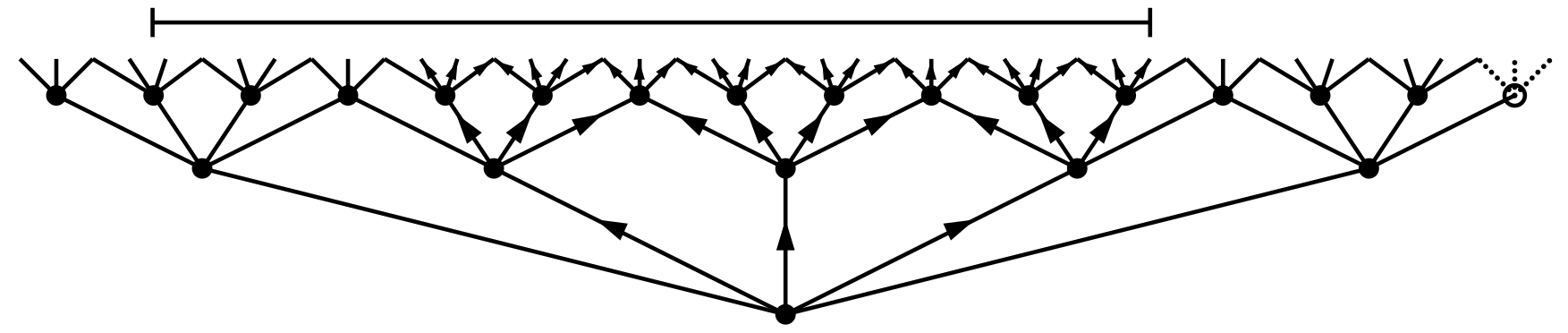}   
        \caption{Worst case boundary region}
        \label{fig:happyworst}
     \end{subfigure}
     \caption{The best and worst case boundary regions for the HaPPY code (upto layer 2), following \cite{Pastawski_2015}}
   \end{figure*}
\section{Rate of the code}
\label{sec:a3}
In this section the rate of the 13-sided code and the 17-sided code is calculated. The process is outlined in \cite{Pastawski_2015} for the HaPPY code and we adapt it here for the 13-sided and 17-sided codes.\par As a result of the $(x,4)$, geometry of the underlying tesselation, there are two types of tensors in the tensor network.
\begin{itemize}
    \item $f_k$-type tensor: Tensor in layer $k$ which is connected to exactly one tensor in layer $k-1$
    \item $g_k$-type tensor: Tensor in layer $k$ which is connected to exactly two tensors in layer $k-1$.
\end{itemize}
The number of tensors in the $k-th$ and $(k-1)-th$ layer are related by a recursion relation
\begin{equation}
    \label{eq:recursion}
    \begin{pmatrix}
        f_k \\ g_k
    \end{pmatrix}
    =
    \textbf{M}
    \begin{pmatrix}
        f_{k-1} \\ g_{k-1}
    \end{pmatrix}
\end{equation}
For a tensor in the $k-th$ layer, each of the two legs adjacent to the leg/legs connecting it to a $(k-1)-th$ layer tensor give rise to a $g_{k+1}$-type tensor. The rightmost leg of one tensor and the leftmost leg of its neighbor in layer $k$ together give a single $g_{k+1}$-type tensor in the $(k+1)-th$ layer. In this manner each tensor in the $k-th$ layer gives two $g_{k+1}$-type tensors in the $(k+1)-th$ layer; one on its right and one on its left. However, since the tensors in a layer form a closed ring, each $g_{k+1}$-type tensor is shared by two adjacent parents. We can therefore attribute only one unique $g_{k+1}$-type tensor to each tensor in the $k-th$ layer. This ensures that there is no double counting of the $g_{k+1}$-type tensor. Without loss of generality, we assign to each tensor in layer $k$ the $g_{k+1}$-type tensor formed from its rightmost leg of the layer $k$ tensor. Thus the $g_{k+1}$-type tensor formed from its leftmost leg is then assigned to the adjacent tensor on its left in layer $k$. All the remaining non-extreme legs of a tensor in the $k-th$ layer give $f_{k+1}$-type tensors. In the 13-sided code, a $f_k$-type tensor has 12 legs connected to the $(k+1)-th$ layer. Out of these 12 legs, the two extreme legs will give $g_{k+1}$-type tensors but only one is assigned to the tensor. The remaining 10 legs give, 10 $f_{k+1}$ type tensors. Similarly, a $g_k$ type tensor has 11 legs connected to $(k+1)-th$ layer. Thus there will be 9 $f_{k+1}$ tensors and 1 unique $g_{k+1}$ tensor. Thus the recursion matrix \textbf{M}=\textbf{M}$_{13}$ for the 13-sided code is

\begin{equation}
\label{eq:13recumat}
    \textbf{M}_{13}=\begin{pmatrix}
        10 & 9 \\ 1 & 1
    \end{pmatrix}
\end{equation}
The initial condition is, 
\begin{equation}
\label{eq:13inicond}
    \begin{pmatrix}
        f_1\\g_1
    \end{pmatrix}=\begin{pmatrix}
        13\\0
    \end{pmatrix}
\end{equation}
We can now solve Eq. (\ref{eq:recursion}). Note that 
\begin{equation}
    \begin{pmatrix}
        f_n\\g_n
    \end{pmatrix}=\textbf{M}^{n-1}_{13}\begin{pmatrix}
        13\\0
    \end{pmatrix}
\end{equation}
The eigenvalues and eigenvectors of \textbf{M}$_{13}$ are
\begin{equation}
\label{eq:eigen13}
    \begin{aligned}
        v_+=\begin{pmatrix}
            \frac{3}{2}(3+\sqrt{13})\\1
        \end{pmatrix} \quad & \quad \lambda_+=\frac{1}{2}(11+3\sqrt{13})\\
        v_-=\begin{pmatrix}
            \frac{3}{2}(3-\sqrt{13})\\1
        \end{pmatrix} \quad & \quad \lambda_-=\frac{1}{2}(11-3\sqrt{13})
    \end{aligned}
\end{equation}
Writing $\begin{pmatrix}
    13\\0
\end{pmatrix}$ in terms of $v_+$ and $v_-$, we get
\begin{equation}
\label{eq:relation0}
    \begin{aligned}
        \begin{pmatrix}
    13\\0
\end{pmatrix}=c_+v_++c_-v_-\\\text{where } c_+=\frac{\sqrt{13}}{3}\text{, }c_-=-\frac{\sqrt{13}}{3}
    \end{aligned}
\end{equation}
Hence,
\begin{equation}
\label{eq:relation}
    \begin{pmatrix}
        f_n\\g_n
    \end{pmatrix}=c_+\lambda_+^{n-1}v_++c_-\lambda_-^{n-1}v_-
\end{equation}
The number of boundary legs in the $n-th$ layer is \begin{equation}
\label{eq:boundary13}
    \mathcal{N}_{\text{boundary}}=af_n+bg_n
\end{equation} where $a=12$ and $b=11$ are the numbers of outward legs of an f-type and a g-type tensor, respectively. The number of bulk legs is \begin{equation}
    \mathcal{N}_{bulk}=1+\sum\limits_{k=1}^n (f_k+g_k)
\end{equation}
\begin{figure*}[!t]
     \centering
     \begin{subfigure}[t]{0.49\textwidth}
\includegraphics[width=\linewidth,height=0.25\textheight,keepaspectratio]{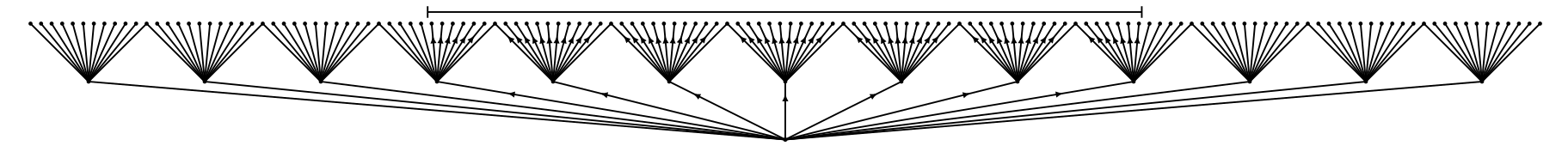}
         \caption{Best case boundary region}
         \label{fig:13best}
     \end{subfigure}
     \hfill
     \begin{subfigure}[t]{0.49\textwidth}
\includegraphics[width=\linewidth,height=0.25\textheight,keepaspectratio]{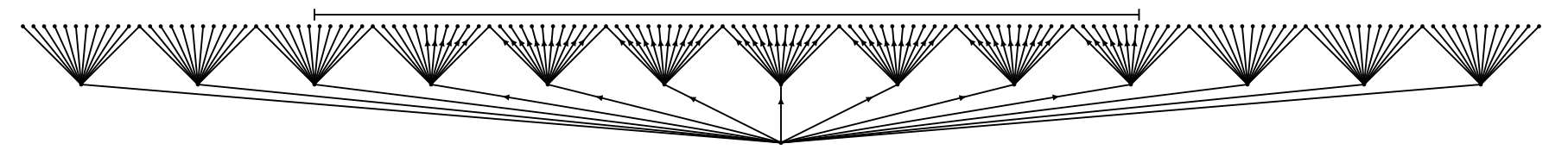}   
        \caption{Worst case boundary region}
        \label{fig:13worst}
     \end{subfigure}
     \caption{The best and worst case boundary regions for the 13-sided code (upto layer 1)}
   \end{figure*}

Thus the rate of the code with $n$ layers is 
\begin{equation}
\begin{aligned}
    &R_{13}= \frac{\mathcal{N}_{\text{bulk}}}{\mathcal{N}_{\text{boundary}}}=\frac{1+\sum\limits_{k=1}^n (f_k+g_k)}{af_n+bg_n} \\
    =&\scalebox{1.15}{$\frac{1+\sum\limits_{k=1}^n\big[ c_+\lambda_+^{k-1}v_{+_0}+c_-\lambda_-^{k-1}v_{-_0}+c_+\lambda_+^{k-1}v_{+_1}+c_-\lambda_-^{k-1}v_{-_1} \big]}{a\big[c_+\lambda_+^{n-1}v_{+_0}+c_-\lambda_-^{n-1}v_{-_0}\big]+b\big[c_+\lambda_+^{n-1}v_{+_1}+c_-\lambda_-^{n-1}v_{-_1} \big]}$}\\ & \text{where } v_{\pm}=\begin{pmatrix}
        v_\pm^0\\v_\pm^1
    \end{pmatrix}\\
    &=\scalebox{1.15}{$\frac{1+c_+v_{+_0}\frac{\lambda_+^n-1}{\lambda_+-1}+c_-v_{-_0}\frac{\lambda_-^n-1}{\lambda_--1}+c_+v_{+_1}\frac{\lambda_+^n-1}{\lambda_+-1}+c_-v_{-_1}\frac{\lambda_-^n-1}{\lambda_--1}}{a\big[c_+\lambda_+^{n-1}v_{+_0}+c_-\lambda_-^{n-1}v_{-_0}\big]+b\big[c_+\lambda_+^{n-1}v_{+_1}+c_-\lambda_-^{n-1}v_{-_1} \big]}$}\\
    &=\frac{1+(c_+v_{+_0}+c_+v_{+_1})\frac{\lambda_+^n-1}{\lambda_+-1}+(c_-v_{-_0}+c_-v_{-_1})\frac{\lambda_-^n-1}{\lambda_--1}}{(ac_+v_{+_0}+bc_+v_{+_1})\lambda_+^{n-1}+(ac_-v_{-_0}+bc_-v_{-_1})\lambda_-^{n-1}}\\
    &=\frac{1+(c_+v_{+_0}+c_+v_{+_1})\frac{\lambda_+^n-1}{\lambda_+-1}\bigg[1+\mathcal{K}\frac{\lambda_-^n-1}{\lambda_+^n-1}\bigg]}{(ac_+v_{+_0}+bc_+v_{+_1})\lambda_+^{n-1}\bigg[1+\Tilde{\mathcal{K}}{\frac{\lambda_-^{n-1}}{\lambda_+^{n-1}}}\bigg]}
\end{aligned}
\end{equation}
\begin{equation*}
    \begin{aligned}
        =&\frac{\lambda^{1-n}_+(\lambda_+-1)+(c_+v_{+_0}+c_+v_{+_1})({\lambda_+-\lambda_+^{1-n}})\bigg[1+\mathcal{K}\frac{\lambda_-^n-1}{\lambda_+^n-1}\bigg]}{(ac_+v_{+_0}+bc_+v_{+_1})(\lambda_+-1)\bigg[1+\Tilde{\mathcal{K}}{\frac{\lambda_-^{n-1}}{\lambda_+^{n-1}}}\bigg]}\\
    &\text{Here }\mathcal{K}=\frac{c_-v_{-_0}+c_-v_{-_1}}{c_+v_{+_0}+c_+v_{+_1}}\Bigg(\frac{\lambda_+-1}{\lambda_--1}\Bigg)\\&\text{and }\Tilde{\mathcal{K}}=\frac{ac_-v_{-_0}+bc_-v_{-_1}}{ac_+v_{+_0}+bc_+v_{+_1}}
    \end{aligned}
\end{equation*}
In the asymptotic limit, i.e., $n\rightarrow \infty$, the rate becomes
\begin{equation}
    R_{13}=\frac{c_+v_{+_0}+c_+v_{+_1}}{ac_+v_{+_0}+bc_+v_{+_1}}\Bigg(\frac{\lambda_+}{\lambda_+-1}\Bigg)\approx 0.09245 
\end{equation}
A similar calculation can be done for the 17-sided code. The recursion matrix is 
\begin{equation}
    \label{eq:17recmat}
    \textbf{M}_{17}=\begin{pmatrix}
        14&13\\1&1
    \end{pmatrix}
\end{equation}
The initial condition is
\begin{equation}
    \begin{pmatrix}
        f_1\\g_1
    \end{pmatrix}=\begin{pmatrix}
        17\\0
    \end{pmatrix}
\end{equation}
Finally $a=16$ and $b=15$. After carrying out the same steps as above, the rate at the asymptotic limit is
\begin{equation}
    R_{17}\approx 0.0672673 
\end{equation}
\section{Reconstruction of bulk operator from a connected boundary}
\label{sec:a4}
We study the size of the connected boundary region required to reconstruct the central tensor. The process is outlined in \cite{Pastawski_2015} for the HaPPY code and we adapt it here for the 13-sided and 17-sided codes. \par
\begin{figure*}[!t]
     \centering
     \begin{subfigure}[t]{0.49\textwidth}
\includegraphics[width=\linewidth,height=0.25\textheight,keepaspectratio]{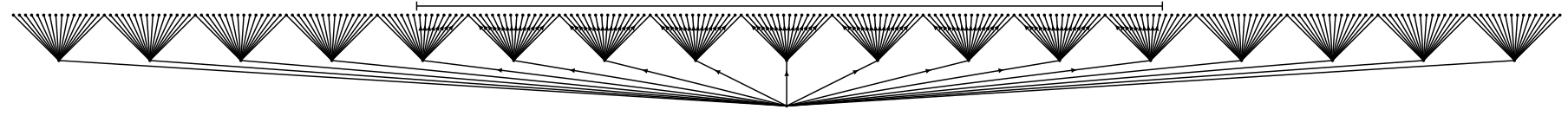}
         \caption{Best case boundary region}
         \label{fig:17best}
     \end{subfigure}
     \hfill
     \begin{subfigure}[t]{0.49\textwidth}
\includegraphics[width=\linewidth,height=0.25\textheight,keepaspectratio]{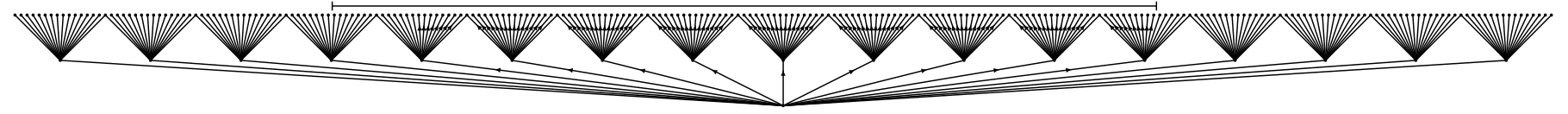}   
        \caption{Worst case boundary region}
        \label{fig:17worst}
     \end{subfigure}
     \caption{The best and worst case boundary regions for the 17-sided code (upto layer 1)}
   \end{figure*}

 Because the tensor network is discrete, the smallest boundary required to reconstruct the central tensor may vary as the chosen boundary region is translated along the entire boundary. The ``\textit{best}" case is defined as the size of the boundary region which requires least number of legs to reconstruct the center. For a central tensor with $2m-1$ side legs and one bulk leg, we need access to at least $m$ side legs connected to $m$ tensors in layer 1 to reconstruct the bulk leg. Now the smallest connected region which can reconstruct these $m$ tensors in layer 1 is the one which has exactly all boundary legs for the middle $m-2$ tensors and the adjacent $m$ legs of the 2 corner tensors. In layer 2, we thus need access to all the tensors which are made from these boundary legs of tensors in layer 1. Similar construction continues to subsequent layers where the minimum boundary region of a layer $k$ has exactly all the legs of the middle tensors in layer $k$ and the adjacent $m$ legs of the extreme tensors. See Fig.  \ref{fig:happybest} for the  HaPPY code\cite{Pastawski_2015}. The tensor network is opened in the form of a tree diagram. Figs. \ref{fig:13best} and \ref{fig:17best} show the best case regions for the 13-sided code and 17-sided code respectively. \\
The ``\textit{worst}'' case is the minimum size of a connected boundary region that can reconstruct the center irrespective of its position. In layer 1, having access to any $m$ tensors can reconstruct the layer 0 tensor. Thus the boundary region of layer 0 contains exactly $m$ connected legs. In layer 1, the boundary region includes exactly $m$ legs of the rightmost tensor which is connected to the chosen boundary region of layer 0, all legs of the remaining tensors connected to the boundary region of layer 0. Additionally, it includes exactly $m-1$ legs of the layer 1 tensor adjacent to the leftmost tensor constructed using the boundary region of layer 0. This adjacent tensor is therefore exactly one boundary leg short of being reconstructible and thus exactly $m$ tensors can be accessed in layer 1 which corresponds to the chosen boundary region of layer 0. In each subsequent layer $k$, the boundary region will have exactly $m$ legs of the rightmost tensor connected to the chosen boundary region of layer $k-1$, and all the legs of the rest of tensors connected to the chosen boundary region of layer $k-1$. Additionally, it will include exactly $m-1$ legs of the tensor adjacent to the leftmost tensor connected to the boundary region of layer $k-1$. It is easily seen that a region of this size can reconstruct the central tensor irrespective of its translation along the boundary as finally it always reconstructs exactly $m$ adjacent tensors in layer 1. See Fig. (\ref{fig:happyworst}) for the easier case of HaPPY code. Figs(\ref{fig:13worst}) and (\ref{fig:17worst}) are the worst case regions for the 13-sided code and 17-sided code.

The recursion relations can be seen from the tree diagrams (Figs. \ref{fig:13best}, \ref{fig:13worst}, \ref{fig:17best}, \ref{fig:17worst}). The recursion matrix \textbf{M} will be the same as before, since each $f_k$-type  and $g_k$-type tensor produce the same number of $f_{k+1}$-type and $g_{k+1}$-type tensor. However, the initial condition will change and in each layer a fixed number of tensors will have to be subtracted. First we review the recursion relation for the $best$ scenario in the HaPPY code as done in \cite{Pastawski_2015} and then extend the same logic to the 13-sided code and the 17-sided code. For the HaPPY code, the initial condition changes to $\begin{pmatrix}
    3\\0
\end{pmatrix}$. Then, we need to remove two $g_{k+1}$-type tensors connected to the extreme tensors included in the $k$-th layer (See Fig. {\ref{fig:happybest}}). However, as discussed in Section \ref{sec:a3}, in order to avoid double counting of $g_{k+1}$-tensor we attribute a $g_{k+1}$-tensor to its parent in the $k$-th layer only if it is formed from the rightmost leg of its parent. Thus, only one $g_{k+1}$-type tensors is removed and the recursion relation becomes
\begin{equation}
    \begin{pmatrix}
        f_{k+1} \\ g_{k+1}
    \end{pmatrix}= \textbf{M}_{\text{HaPPY}}\begin{pmatrix}
        f_k \\ g_k
    \end{pmatrix}-\begin{pmatrix}
        0\\1
    \end{pmatrix}
\end{equation}
Similar logic gives the ``best" case of the 13-sided code and the 17-sided code. In the 13-sided code the initial condition becomes $\begin{pmatrix}
    7\\0
\end{pmatrix}$. In each layer eight $f_{k+1}$-type and two $g_{k+1}$-type tensors are removed (See Fig. (\ref{fig:13best})). Again to avoid overcounting, only one $g_{k+1}$-type tensor is counted. Thus, the recursion is
\begin{equation}
\label{eq:13bestrecursion}
    \begin{pmatrix}
        f_{k+1} \\ g_{k+1}
    \end{pmatrix}= \textbf{M}_{\text{13}}\begin{pmatrix}
        f_k \\ g_k
    \end{pmatrix}-\begin{pmatrix}
        8\\1
    \end{pmatrix}
\end{equation}
and the initial condition is
\begin{equation}
    \begin{pmatrix}
        f_1\\g_1
    \end{pmatrix}=
        \begin{pmatrix}
            7\\0
        \end{pmatrix}
\end{equation}
Similarly for the ``best" case of the 17-sided code the recursion relation is (See Fig. (\ref{fig:17best}))
\begin{equation}
    \begin{pmatrix}
        f_{k+1} \\ g_{k+1}
    \end{pmatrix}= \textbf{M}_{\text{17}}\begin{pmatrix}
        f_k \\ g_k
    \end{pmatrix}-\begin{pmatrix}
        12\\1
    \end{pmatrix}
\end{equation}
and the initial condition is
\begin{equation}
    \begin{pmatrix}
        f_1\\g_1
    \end{pmatrix}=\begin{pmatrix}
            9\\0
    \end{pmatrix}
\end{equation}
For the worst case scenario, only the initial condition changes. In particular the value of $f_1$ increases by 1. It is apparent from Figs. (\ref{fig:happyworst}), (\ref{fig:13worst}), and (\ref{fig:17worst}), that in the final layer where the recursion ends, an extra $f$-type tensor is counted. However in the asymptotic limit, this overcount of a single tensor is negligible. The initial condition for the worst case of the 13-sided code becomes $
    \begin{pmatrix}
        8\\0
    \end{pmatrix}
$ and for the 17-sided code becomes $\begin{pmatrix}
    10\\0
\end{pmatrix}$.
\\
We now solve the recursion relation for the best case of the 13-sided code (see Eq. (\ref{eq:13bestrecursion})). The other cases follow by similar procedure.
\begin{equation}
\begin{pmatrix}
     f_{k+1} \\ g_{k+1}
    \end{pmatrix}= \textbf{M}_{13}\begin{pmatrix}
        f_k \\ g_k
    \end{pmatrix}-
        \textbf{d}
\end{equation}
where $\textbf{d}=\begin{pmatrix}
    8\\1
\end{pmatrix}$
The fixed point of this relation is
\begin{equation}
    \begin{aligned}
    \begin{pmatrix}
        f \\ g
    \end{pmatrix}&= \textbf{M}_{13}\begin{pmatrix}
        f \\ g
    \end{pmatrix}-
        \textbf{d}\\
    \implies  \begin{pmatrix}
        f \\ g
    \end{pmatrix}&= (\textbf{M}_{13}-\mathbf{I})^{-1}\textbf{d}\\
    &=\begin{pmatrix}
        9&9\\1&0
    \end{pmatrix}^{-1}\begin{pmatrix}
        8\\1
    \end{pmatrix}\\&=\begin{pmatrix}
        1\\-\frac{1}{9}
    \end{pmatrix}
    \end{aligned}
\end{equation}
We can rewrite Eq. (\ref{eq:13bestrecursion}) as
\begin{equation}
\begin{aligned}
    &\Bigg[\begin{pmatrix}
        f_{k+1}\\g_{k+1}
    \end{pmatrix}-\begin{pmatrix}
        f\\g
    \end{pmatrix}\Bigg]=\textbf{M}_{13}\Bigg[\begin{pmatrix}
        f_{k}\\g_{k}
    \end{pmatrix}-\begin{pmatrix}
        f\\g
    \end{pmatrix}\Bigg]\\ \implies  &\Bigg[\begin{pmatrix}
        f_{k+1}\\g_{k+1}
    \end{pmatrix}-\begin{pmatrix}
        f\\g
    \end{pmatrix}\Bigg]=\textbf{M}_{13}^{k}\Bigg[\begin{pmatrix}
        f_{1}\\g_{1}
    \end{pmatrix}-\begin{pmatrix}
        f\\g
    \end{pmatrix}\Bigg]\\
\end{aligned}
\end{equation}
As before, this relation is solved by writing $
    \Bigg[\begin{pmatrix}
        f_{1}\\g_{1}
    \end{pmatrix}-\begin{pmatrix}
        f\\g
    \end{pmatrix}\Bigg]$ as a linear combination of the eigenvectors of \textbf{M}$_{13}$, $v_+$ and $v_-$ (see Eq. (\ref{eq:eigen13})). Thus we get
    \begin{equation}
    \begin{aligned}
        &\Bigg[\begin{pmatrix}
        f_{n}\\g_{n}
    \end{pmatrix}-\begin{pmatrix}
        f\\g
    \end{pmatrix}\Bigg]=\tilde{c}_+\lambda_+^{n-1}v_++\tilde{c}_-\lambda_-^{n-1}v_-\\
    \implies &\begin{pmatrix}
        f_{n}\\g_{n}\end{pmatrix}=\tilde{c}_+\lambda_+^{n-1}v_++\tilde{c}_-\lambda_-^{n-1}v_-+\begin{pmatrix}
        f\\g
    \end{pmatrix}\\
    &\text{ where } \tilde{c}_+=\frac{1}{234}(13+33\sqrt{13}) \quad \tilde{c}_-=\frac{1}{234}(13-33\sqrt{13}) 
    \end{aligned}
    \end{equation}
Thus, the number of legs in the connected boundary region is \begin{equation}
\label{eq:best13}
    \begin{aligned}
        \mathcal{N_\text{best}}=&12f_{n}+11g_{n}-10\\
        =&12(\tilde{c}_+\lambda_+^{n-1}v_{+_0}+\tilde{c}_-\lambda_-^{n-1}v_{-_0}+f)+\\&11(\tilde{c}_+\lambda_+^{n-1}v_{+_1}+\tilde{c}_-\lambda_-^{n-1}v_{-_1}+g)-10
    \end{aligned}
\end{equation}
Using Eqs. (\ref{eq:boundary13}) and (\ref{eq:best13}) ratio of number of legs in the connected boundary region to the total number of boundary legs can be calculated.
\begin{equation}
\begin{aligned}
    &f_{13}^{\text{best}}=\frac{\mathcal{N}_{\text{best}}}{\mathcal{N}_\text{boundary}}\\=&\frac{a(\tilde{c}_+\lambda_+^{n-1}v_{+_0}+\tilde{c}_-\lambda_-^{n-1}v_{-_0}+f)}{a\big[c_+\lambda_+^{n-1}v_{+_0}+c_-\lambda_-^{n-1}v_{-_0}\big]+b\big[c_+\lambda_+^{n-1}v_{+_1}+c_-\lambda_-^{n-1}v_{-_1} \big]}\\+&\frac{+b(\tilde{c}_+\lambda_+^{n-1}v_{+_1}+\tilde{c}_-\lambda_-^{n-1}v_{-_1}+g)-10}{a\big[c_+\lambda_+^{n-1}v_{+_0}+c_-\lambda_-^{n-1}v_{-_0}\big]+b\big[c_+\lambda_+^{n-1}v_{+_1}+c_-\lambda_-^{n-1}v_{-_1} \big]}\\
   & \text{where $a=12$\quad $b=11$}\\=&\frac{\tilde{c}_+\Big(12v_{+_0}+11v_{+_1}+k_1\frac{\lambda_-^{n-1}}{\lambda_+^{n-1}}+k_2\frac{1}{\lambda_+^{n-1}}\Big)}{c_+\Big(12v_{+_0}+11v_{+_1}+k_3\frac{\lambda_-^{n-1}}{\lambda_+^{n-1}}\Big)}\\
   &\text{where } k_1=\frac{\tilde{c}_-}{\tilde{c}_+}(av_{-_0}+bv_{-_1})\\
   & k_2=\frac{1}{\tilde{c}_+}(af+bg-10)\quad k_3=\frac{c_-}{c_+}(av_{-_0}+bv_{-_1})
\end{aligned}
\end{equation}
Thus in the asymptotic limit, i.e., $n\rightarrow\infty$, this becomes
\begin{equation}
    f_{13}^{\text{best}}=\frac{\mathcal{N}_{\text{best}}}{\mathcal{N}_\text{boundary}}=\frac{\tilde{c}_+}{c_+}\approx 0.469302
\end{equation}
The ratio for remaining best and worst cases can also be calculated in the same way. They are
\begin{equation}
       f^{\text{worst}}_{13}=\frac{\mathcal{N}_\text{worst}}{\mathcal{N}_{\text{boundary}}}=0.546225
   \end{equation}
\begin{equation}
       f^{\text{worst}}_{17}=\frac{\mathcal{N}_\text{worst}}{\mathcal{N}_{\text{boundary}}}=0.533634
   \end{equation}
\begin{equation}
       f^{\text{best}}_{17}=\frac{\mathcal{N}_\text{best}}{\mathcal{N}_{\text{boundary}}}=0.47481
   \end{equation}  
\section{Reconstruction of bulk operator from disconnected boundary}
\label{sec:a5}
First we will show that for the 13-sided code, there is no fixed number of boundary legs whose erasure can prevent the central tensor from being reconstructed. 
\begin{theorem}
    In the 13-sided code, there does not exist a layer $l$ such that for all layers $n+l$, $n\geq0$, erasure of some fixed number of legs $k$ will lead to the erasure of the central bulk qudit.
\end{theorem}
\begin{proof}
    Suppose, by contradiction, there exists a layer $l$ such that for all layers $n+l$, $n\geq0$, erasing $k$ legs will prevent the center from reconstructing.  \par  Consider a hypothetical tensor network where there are only $g$ type tensors, i.e, two adjacent boundary legs of layer $l$ give one $g_{l+1}$ type tensor in layer $l+1$. Suppose $m_l$ boundary legs are erased at layer $l$. The scenario which requires the least number of boundary legs in layer $l+1$ to be erased such that the $m_l$ legs of layer $l$ are erased, when the erased legs are adjacent. Thus there are $\lceil\frac{m_l}{2}\rceil$ $g_{l+1}$ type tensors. For the 13-sided code, a $g$-type tensor has 13 side legs out of which 11 side legs connected to the outer level. Erasing fewer than 5 boundary legs will mean that the tensor is recoverable by the greedy algorithm. Thus the number of minimum erased ($m_{l+1}$) legs in layer $l+1$ follows the relation, $m_{l+1}\geq 5\frac{m_l}{2}$. Applying the same argument for the next layer, implies at least $\lceil\frac{m_{l+1}}{2}\rceil$, $g_{l+2}$ type tensors need to be erased in layer $l+2$. Thus in layer $l+2$ we need to erase $m_{l+2}\geq \Big(\frac{5}{2}\Big)m_{l+1}$ boundary legs. Thus by induction, we see that in layer $l+n$ we need to erase at least $m_{l+n}\geq \Big(\frac{5}{2}\Big)^nm_l$ legs. Since this sequence diverges with $n$, so for any $m_l\geq 1$, there exists a $n$, such that $m_{l+n}>k$. Choose $m_l=1$ and find such a $n$. Since $m_{l+n}>k$, it is clear that erasing $k$ legs in the $l+n$-th layer won't erase even 1 leg in the $l$-th layer. Hence the center cannot be erased, since erasing less than 6 of layer 1 implies the center can be reached. The model above assumed that every pair of adjacent legs forms a $g$-type tensor. However, this is not the case in the 13-sided code as a pair of legs which gives a $g$ type tensor are surrounded by legs which each give one $f$ type tensor. Thus the erasure propagates much faster in the 13-sided code. Hence for the 13-sided code $m_{l+n}>\Big(\frac{5}{2}\Big)^nm_l$. It follows that there doesn't exist any layer $l$ such that for layers beyond and including it, erasures of some fixed $k$ legs will lead to the erasure of the central tensor. 
\end{proof}Similar logic applies to the 17-sided code where the relation is $m_{l+n}=\Big(\frac{7}{2}\Big)^nm_l$, because a $g$-type tensor requires $\geq$7 erased legs. \\ Now we prove that there exists an erasure threshold $\epsilon_c$ such that for erasure probabilities $\epsilon<\epsilon_c$, the probability that the center will be erased falls doubly exponentially with the number of layers. For a modified HaPPY code consisting of a single central pentagon tensor with one bulk leg surrounded by hexagon tensors with no bulk legs, this procedure was carried out in \cite{Pastawski_2015}. We adapt it here to prove the existence of an erasure threshold for the 13-sided code (Theorem \ref{thm:13thresh}). Similar proof follows for the 17-sided code(Theorem \ref{thm:17thresh}). 
\begin{proof}(Theorem \ref{thm:13thresh})
    In this proof we reverse the indexing of the layers. The boundary is denoted as the layer 0 and the numbering increases as we go towards the center. Thus the zeroth layer is simply the boundary legs. We use the hierarchical recovery method instead of the greedy algorithm. Hierarchical recovery method is similar to the greedy algorithm with one extra restriction: once tensors in layer $j+1$ are recovered, a tensor in layer $j$ cannot be recovered using them. In particular suppose all tensors up to layer $j-1$ are recovered. These are used to recover the tensors in layer $j$, which in turn are used for layer $j+1$. Now it is possible that some tensors in layer $j$ which were earlier not recovered, can be recovered using these tensors in level $j+1$. Greedy algorithm allows this recovery, but the hierarchical recovery method does not. Since hierarchical recovery recovers a subset of what greedy recovers, the erasure probability of a tensor in a given layer using greedy algorithm cannot be greater than the hierarchical recovery method. Thus proving doubly exponential decay of erasure probability for the hierarchical recovery method suffices. A tensor in layer $j$ has either one or two parents in layer $j+1$ because of the chosen tiling. Furthermore the two parents have to be adjacent. Thus,  erasures between two tensors can be correlated only if they are adjacent to each other. \\ Let $s_j$ be the probability that a single tensor in layer $j$ is erased and $d_j$ be the probability that two adjacent tensors in layer $j$ are erased. Note that $d_j\neq s_j^2$, except when $j=0$, because the two adjacent tensors share a common descendant and thus their erasures could be correlated. Consider a $f$-type tensor in layer $j$. It has 12 children in the previous layer and 6 of them need to be erased for this tensor to be erased. Since the last 4 children can account for at most 4 erasures, at least 2 descendants of the first 8 descendants need to be erased. The same holds for a $g$-type tensor.
    Among the $8C2=28$ pairs, 7 are adjacent and 21 are not. Thus we get the bound \begin{equation}
    \label{eq:srec}
        \implies s_j\leq7d_{j-1}+21s_{j-1}^2
    \end{equation}
    Now consider that two adjacent tensors in layer $j$ are erased. These tensors can either both be $f$-type or one can be $f$ and other can be $g$. Suppose one of the tensors (A) is an $f$-type tensor and the other is a $g$-type tensor (B). Both share exactly one descendant in layer $j-1$. In order for A to be erased, out of the first 8 unique descendants(those farthest from the shared descendant), 2 need to be erased which has probability $(7d_{j-1}+21s_{j-1}^2)$. Similarly for the $g$-type to be erased, out of the last 7 unique descendants(those farthest from the shared descendant), 1 needs to be erased which has probability $7s_{j-1}$. Since these descendants of A and B which need to be erased are not adjacent their erasures are not correlated. Hence,
    \begin{equation}
    \label{eq:drec}
        \implies{d_j}\leq 7s_{j-1}(7d_{j-1}+21s_{j-1}^2)
    \end{equation}
    In order to solve Eq. (\ref{eq:srec}) and Eq. (\ref{eq:drec}) we first find the stable point.
    \begin{equation}
        \begin{aligned}
            &s=7d+21s^2\\
            &d=7s(7d+21s^2)=7s^2\\
            \implies &s=10d\\
            \implies &d=\frac{1}{700} \qquad s=\frac{1}{70}
        \end{aligned}
    \end{equation}
    Now we make the induction hypothesis,
    \begin{equation}
    \label{eq:hypo}
    \begin{aligned}
        &s_j\leq s\Big(\frac{s_0}{s}\Big)^{\lambda^j}\\
        &d_j\leq d\Big(\frac{s_0}{s}\Big)^{\lambda^{j+1}}\\
        &\text{and } s_0\leq s\\
        \text{where }& \lambda=\frac{1+\sqrt{5}}{2}\quad \implies \lambda^2=\lambda+1
    \end{aligned}
    \end{equation}
    This ansatz follows from \cite{Pastawski_2015}.
    Note that $s_0$ is the same as erasure probability of a single boundary leg erasure and since boundary legs erasures are not correlated, $d_0=s_0^2$. Clearly the above hypothesis is satisfied for $j=0$ as, $s_0\leq s(\frac{s_0}{s})$ and $d_0=s_0^2=\Big(\frac{s_0}{s}\Big)^2s^2 \leq \Big(\frac{s_0}{s}\Big)^\lambda s^2$. Since $d=7s^2$, $\implies d_0\leq \Big(\frac{s_0}{s}\Big)^\lambda s^2 \leq \Big(\frac{s_0}{s}\Big)^\lambda d$. Now to prove the induction step suppose Eq. (\ref{eq:hypo}) is true for $j$. From the recursion relation,
    \begin{equation}
    \begin{aligned}
        s_{j+1}&\leq 7d\Big(\frac{s_0}{s}\Big)^{\lambda^{j+1}}+21s^2\Big(\frac{s_0}{s}\Big)^{2\lambda^{j}}\\&=\Big(\frac{s_0}{s}\Big)^{\lambda^{j+1}}\Big(7d+21s^2\Big(\frac{s_0}{s}\Big)^{\lambda^j(2-\lambda)}\Big)\\&=\Big(\frac{s_0}{s}\Big)^{\lambda^{j+1}}\Big(7d+21s^2\Big(\frac{s_0}{s}\Big)^{\lambda^{j-2}}\Big)\\&\leq \Big(\frac{s_0}{s}\Big)^{\lambda^{j+1}}\Big(7d+21s^2\Big)\\&=s\Big(\frac{s_0}{s}\Big)^{\lambda^{j+1}}
    \end{aligned}
    \end{equation}
    The third equality follows from $\lambda^2=\frac{1}{2-\lambda}$. Similarly for $d_{j+1}$:
    \begin{equation}
    \begin{aligned}
        d_{j+1}&\leq \left(7d\Big(\frac{s_0}{s}\Big)^{\lambda^{j+1}}+21s^2\Big(\frac{s_0}{s}\Big)^{2\lambda^{j}}\right)7s\Big(\frac{s_0}{s}\Big)^{\lambda^{j}}\\
        &=49sd\Big(\frac{s_0}{s}\Big)^{\lambda^{j}(\lambda+1)}+147s^3\Big(\frac{s_0}{s}\Big)^{3\lambda^j}\\
        &=49sd\Big(\frac{s_0}{s}\Big)^{\lambda^{j+2}}+147s^3\Big(\frac{s_0}{s}\Big)^{\lambda^{j+2}}\Big(\frac{s_0}{s}\Big)^{\lambda^{j-2}}\\
        &=\Big(\frac{s_0}{s}\Big)^{\lambda^{j+2}}\left(49sd+147s^3\Big(\frac{s_0}{s}\Big)^{\lambda^{j-2}}\right)\\&\leq \Big(\frac{s_0}{s}\Big)^{\lambda^{j+2}}\left(49sd+147s^3\right)\\&=\Big(\frac{s_0}{s}\Big)^{\lambda^{j+2}}7s(7d+21s^2)\\&=d\Big(\frac{s_0}{s}\Big)^{\lambda^{j+2}}
    \end{aligned}
    \end{equation}
    The third equality follows from $\lambda^2=1+\lambda$ and $\lambda^{-2}={2-\lambda}$. Hence Eq. (\ref{eq:hypo}) has been proven. Note that for a tensor network with n-layers, the central tensor is the n-th layer. Hence, its erasure probability $\epsilon_n$ equals $s_n$. Furthermore $s_0=\epsilon$, since $s_0$ is the probability of erasure of a single boundary leg. Choose $\epsilon_c=s=\frac{1}{70}$. Thus the relation of $s_j$. when $j=n$ gives,
    \begin{equation}
        \epsilon_n\leq \epsilon_c\left( \frac{\epsilon}{\epsilon_c}\right)^{\lambda^n}
    \end{equation}
\end{proof}
Similarly, the existence of an erasure threshold can be proven for the 17-sided code (Theorem \ref{thm:17thresh}) for which the recursion relation is
\begin{equation}
    \begin{aligned}
        s_j\leq 9d_{j-1}+36s^2_{j-1}\\
        d_j\leq 9s_{j-1}(9d_{j-1}+36s^2_{j-1})
    \end{aligned}
\end{equation}

Note the erasure threshold found in Theorems. 4 and 5 of the main text, are not the exact erasure thresholds, because of the approximations used, but simply a lower bound on the true erasure threshold. The motive of these theorems was to prove the existence of erasure threshold for the 13-sided code and the 17-sided code rather than finding the exact value. 
\bibliography{refer}
\end{document}